\documentclass[aps,prd,onecolumn,notitlepage,superscriptaddress,nofootinbib]{revtex4-2}
\usepackage{amsmath,amssymb,bm,graphicx,booktabs,xcolor,hyperref}
\hypersetup{colorlinks=true,linkcolor=blue,citecolor=blue,urlcolor=blue}
\begin{document}
\title{Sensitivity of COSI to photon boxes from cascade dark matter decay}
\author{Jun Guo}
\email{jguo\_dm@jxnu.edu.cn}
\affiliation{School of Physics, Jiangxi Normal University, Nanchang 330022, China}
\affiliation{National Gravitation Laboratory, Huazhong University of Science and Technology, Wuhan 430074, China}
\author{Hong Xie}
\affiliation{School of Physics, Jiangxi Normal University, Nanchang 330022, China}
\author{Zhaofeng Kang}
\email{zhaofengkang@gmail.com}
\affiliation{School of Physics, Huazhong University of Science and Technology, Wuhan 430074, China}

\begin{abstract}
We investigate the sensitivity of the Compton Spectrometer and Imager (COSI) to the cascade decay of dark matter (DM), $\chi\to\nu a$, followed by the prompt decay of the axion-like particle (ALP) $a$ into two photons. The resulting photon spectrum has the shape of a box, whose width depends on the ALP mass while its upper endpoint remains at $m_\chi/2$. Using three months of simulated COSI observations, we derive projected lower limits on the DM lifetime for $m_\chi=1$--$9$~MeV and investigate their dependence on the width of the photon box and the treatment of the background. We find that extending the analysis from the vicinity of the upper endpoint to the full energy range of COSI can improve the lifetime sensitivity by more than an order of magnitude. At large DM masses, the largest improvement occurs for boxes of intermediate width, since broader photon spectra can be more readily accommodated by varying the background normalizations. Even for the broadest box considered here, corresponding to $m_a/m_\chi=0.25$, COSI could probe DM lifetimes of order $10^{28}$~s, improving upon the limits we derive from 16 years of INTEGRAL/SPI observations by a factor of about 10--30. We further find that accounting for finite background template statistics weakens the projected Asimov lifetime limits by about $30\%$ for equal simulation and observation exposures, while leaving the relative sensitivity to boxes of different widths largely unchanged.
\end{abstract}
\maketitle

\section{Introduction}
\label{sec:intro}

Light dark matter (DM) in the sub-GeV mass range has received considerable attention in recent years~\cite{Essig:2011nj,Essig:2013goa,Boehm:2003hm,Boehm:2003ha,Essig:2013lka,Yi:2026fmf,Guo:2024sqh,Guo:2023kqt,Liang:2024xcx,Yin:2024lla,Ruz:2024gkl,Roy:2023omw,Langhoff:2022bij,Iles:2024zka,Du:2024afd,Chen:2024ekh,Guo:2025dlk,Sun:2025gyj,Lu:2023cet,Guo:2023hyp,Guo:2026brm}. For DM particles with masses of a few MeV, the nuclear recoil energies in elastic scattering are generally well below the thresholds of conventional direct detection experiments~\cite{Essig:2011nj}. On the other hand, photons produced in DM annihilation or decay can carry an appreciable fraction of the DM rest energy. Gamma-ray observations in the MeV range thus provide a complementary probe of light DM. Although COMPTEL~\cite{Strong:1998ck, Essig:2013goa} and INTEGRAL/SPI~\cite{Siegert:2022jii, Berteaud:2022tws} observations have placed stringent constraints on light DM~\cite{Essig:2013goa,Calore:2022pks}, the sensitivity to continuum emission at MeV energies remains considerably poorer than in the neighboring X-ray and GeV bands. This so-called MeV gap~\cite{ODonnell:2024aaw, Saha:2025wgg} is due in part to the difficulty of reconstructing Compton events and suppressing the instrumental background induced by cosmic rays~\cite{Kierans:2022eid}. 

The upcoming Compton Spectrometer and Imager (COSI), a NASA Small Explorer mission, will survey the sky in the $0.2$--$5$~MeV energy range~\cite{Tomsick:2021wed}. Its germanium detectors provide an energy resolution of order $1\%$ near 1~MeV, and its field of view covers about a quarter of the sky at any given time~\cite{Tomsick:2021wed,Anthony-Petersen:2026oxk}. These properties make COSI particularly suitable for searches for decaying dark matter (DDM) in the Galactic halo~\cite{Caputo:2022dkz}. If the symmetry responsible for DM stability is only approximate, the DM lifetime can naturally be much longer than the age of the Universe~\cite{Ibarra:2013cra}. Even in this case, Galactic DM decay may give rise to an observable photon flux. Since the decay rate per unit volume is proportional to the DM density, a sizable fraction of the signal can originate far from the Galactic center.

Many searches for DDM have focused on monochromatic photons produced in two-body decays such as $\chi\to\nu\gamma$. For instance,~\cite{Foster:2021ngm} used \textit{XMM-Newton} blank-sky observations to search for an X-ray line from the radiative decay of keV sterile neutrinos. At lower energies, ~\cite{Janish:2023kvi} searched for photon lines from eV-scale DM decay using observations from the James Webb Space Telescope. More recently,~\cite{Anthony-Petersen:2026oxk} investigated the sensitivity of COSI to MeV photon lines from Galactic DM decay.

In many dark-sector models, however, the photons are produced in the subsequent decay of a lighter particle. In Ref.~\cite{Guo:2026six}, we studied the complementarity between neutrino and gamma-ray searches for the cascade decay $\chi\to\nu X$, focusing on the effects of the propagation of $X$. Here we consider $\chi\to\nu a$, followed by the prompt decay of the axion-like particle (ALP) $a$ into two photons. Owing to the boost of the ALP, the resulting photon spectrum has the shape of a box~\cite{Ibarra:2012dw,Ibarra:2013eda,Ibarra:2015tya}. For a negligible neutrino mass, the upper endpoint of the box coincides with the line energy $m_\chi/2$ in the direct decay $\chi\to\nu\gamma$. As $m_a$ decreases at fixed $m_\chi$, the two photons per decay are distributed over an increasingly wide energy interval below this endpoint. Consequently, the lifetime limits derived from monochromatic line searches cannot, in general, be directly applied to such cascade decays by simply rescaling the photon yield. In~\cite{Ibarra:2012dw}, the authors derived constraints on photon boxes from DM annihilation and decay using \textit{Fermi}-LAT data. Recently, ~\cite{Giliberti:2026eca} searched for both lines and boxes in the Milky Way halo using 17 years of \textit{Fermi}-LAT observations between 1~GeV and 1~TeV. At MeV energy range, ~\cite{Berteaud:2022tws} and ~\cite{Calore:2022pks} used 16 years of INTEGRAL/SPI observations to constrain the photon continua from primordial black hole evaporation and light DM decay, respectively. Dutra et al.~\cite{Dutra:2025cwn} also considered photon boxes from DM annihilation in their study of the sensitivity of COSI and AMEGO-X to light DM.

In this work, we investigate the sensitivity of COSI to Galactic DM decay into box-shaped photon spectra. In particular, we are interested in how the sensitivity depends on the width of the photon box and how much it can be improved by extending the analysis beyond the vicinity of the upper endpoint. Using three months of simulated observations from the fourth COSI Data Challenge (DC4)~\cite{COSI_DC4}, we compare the projected lifetime limits obtained within $\pm100$~keV of $m_\chi/2$ with those obtained over the full $0.2$--$5$~MeV energy range. We also investigate the impact of uncertainties in the background normalizations and finite background template statistics on the projected sensitivity. Finally, we compare our results with the constraints derived from INTEGRAL/SPI observations.

The paper is organized as follows. In Sec.~\ref{sec:photon_box}, we derive the photon spectrum and the Galactic flux from cascade DM decay. We describe the signal and background spectra in COSI in Sec.~\ref{sec:signal_bg} and present our statistical analysis in Sec.~\ref{sec:statistical_analysis}. In Sec.~\ref{sec:results}, we compare the projected COSI limits with those we derive from INTEGRAL/SPI observations and discuss how broad a photon box COSI can probe for a given DM mass and lifetime. Finally, we summarize our results in Sec.~\ref{sec:discussion}.

\section{Photon boxes from cascade decay}
\label{sec:photon_box}

\subsection{Cascade decay and photon spectrum}
\label{sec:intrinsic_box}

We consider a nonrelativistic fermionic DM particle $\chi$ with mass $m_\chi$, which decays into a neutrino and an axion-like particle (ALP) $a$~\cite{Caputo:2022dkz,Adams:2022pbo,Janish:2023kvi}, followed by the decay of the ALP into two photons,
\begin{equation}
\chi\to\nu+a,\qquad a\to\gamma\gamma.
\label{eq:cascade}
\end{equation}
At low energies, the interactions relevant to the two decays can be parameterized as
\begin{align}
\mathcal{L}_{\chi\nu a}&=a\bar{\chi}\left(g^L_{\chi\nu a}P_L+g^R_{\chi\nu a}P_R\right)\nu+\mathrm{h.c.},\label{eq:L_chi_nu_a}\\
\mathcal{L}_{a\gamma\gamma}&=\frac{1}{4}g_{a\gamma\gamma}aF_{\mu\nu}\widetilde{F}^{\mu\nu}.
\label{eq:L_a_gamma_gamma}
\end{align}
Possible microscopic realizations of these interactions have been discussed in Ref.~\cite{Guo:2026six}. Here we treat the DM lifetime $\tau_\chi$ as a free parameter and assume that the ALP decays promptly. For simplicity, we take $\mathrm{Br}(\chi\to\nu a)=\mathrm{Br}(a\to\gamma\gamma)=1$ and assume that $\chi$ constitutes all of the DM. For more general branching fractions and DM abundances, the signal normalization can be obtained by replacing $\tau_\chi$ with the effective lifetime
\begin{equation}
\tau_{\mathrm{eff}}=\frac{\tau_\chi}{f_\chi\mathrm{Br}(\chi\to\nu a)\mathrm{Br}(a\to\gamma\gamma)},
\label{eq:effective_lifetime}
\end{equation}
where $f_\chi$ denotes the fraction of DM in $\chi$.

Neglecting the neutrino mass, the energy and momentum of the on-shell ALP in the DM rest frame are
\begin{equation}
E_a=\frac{m_\chi^2+m_a^2}{2m_\chi},\qquad p_a=\frac{m_\chi^2-m_a^2}{2m_\chi}.
\label{eq:kinematics}
\end{equation}
Since the ALP is a spin-zero particle, its decay into two photons is isotropic in its rest frame. The photon energy in the DM rest frame is given by
\begin{equation}
E_\gamma=\frac{E_a+p_a\cos\theta_*}{2},
\end{equation}
where $\theta_*$ is the photon emission angle relative to the ALP boost direction. The resulting photon spectrum is uniform between the two kinematic endpoints,
\begin{equation}
E_-=\frac{m_a^2}{2m_\chi},\qquad E_+=\frac{m_\chi}{2}.
\label{eq:endpoints}
\end{equation}
The photon yield per cascade is therefore
\begin{equation}
\frac{dN_\gamma}{dE_\gamma}=\frac{2}{\Delta E}\Theta(E_\gamma-E_-)\Theta(E_+-E_\gamma),
\label{eq:box_spectrum}
\end{equation}
where $\Delta E=E_+-E_-$ and the factor of $2$ accounts for the two photons produced in a single ALP decay. Introducing the mass ratio $\eta\equiv m_a/m_\chi$, the box width can be parameterized as
\begin{equation}
\Delta E = (1-\eta^2)\frac{m_\chi}{2}.
\label{eq:box_width}
\end{equation}

\begin{figure*}[tbp]
 \centering
 \includegraphics[width=.485\textwidth]{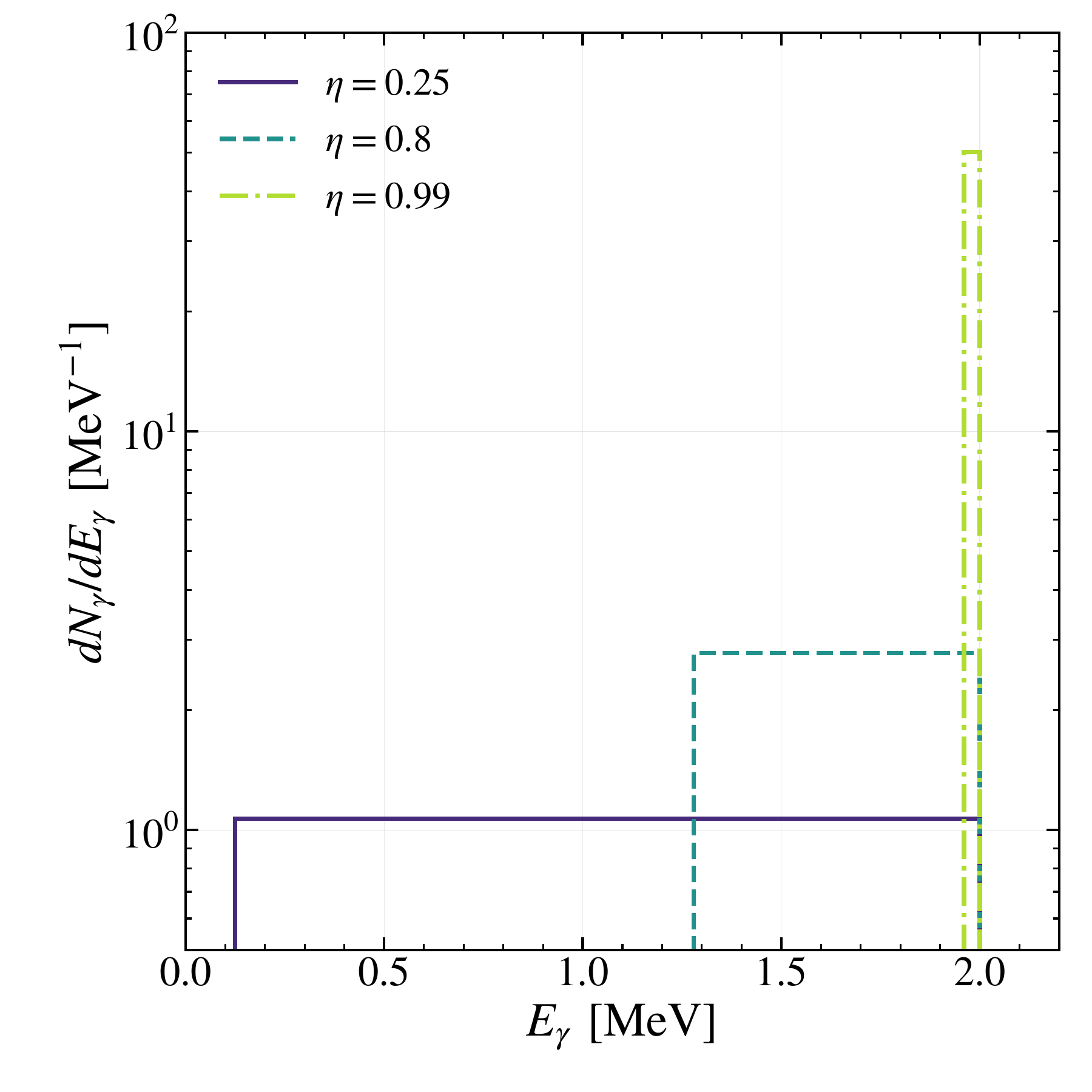}\hfill
 \includegraphics[width=.485\textwidth]{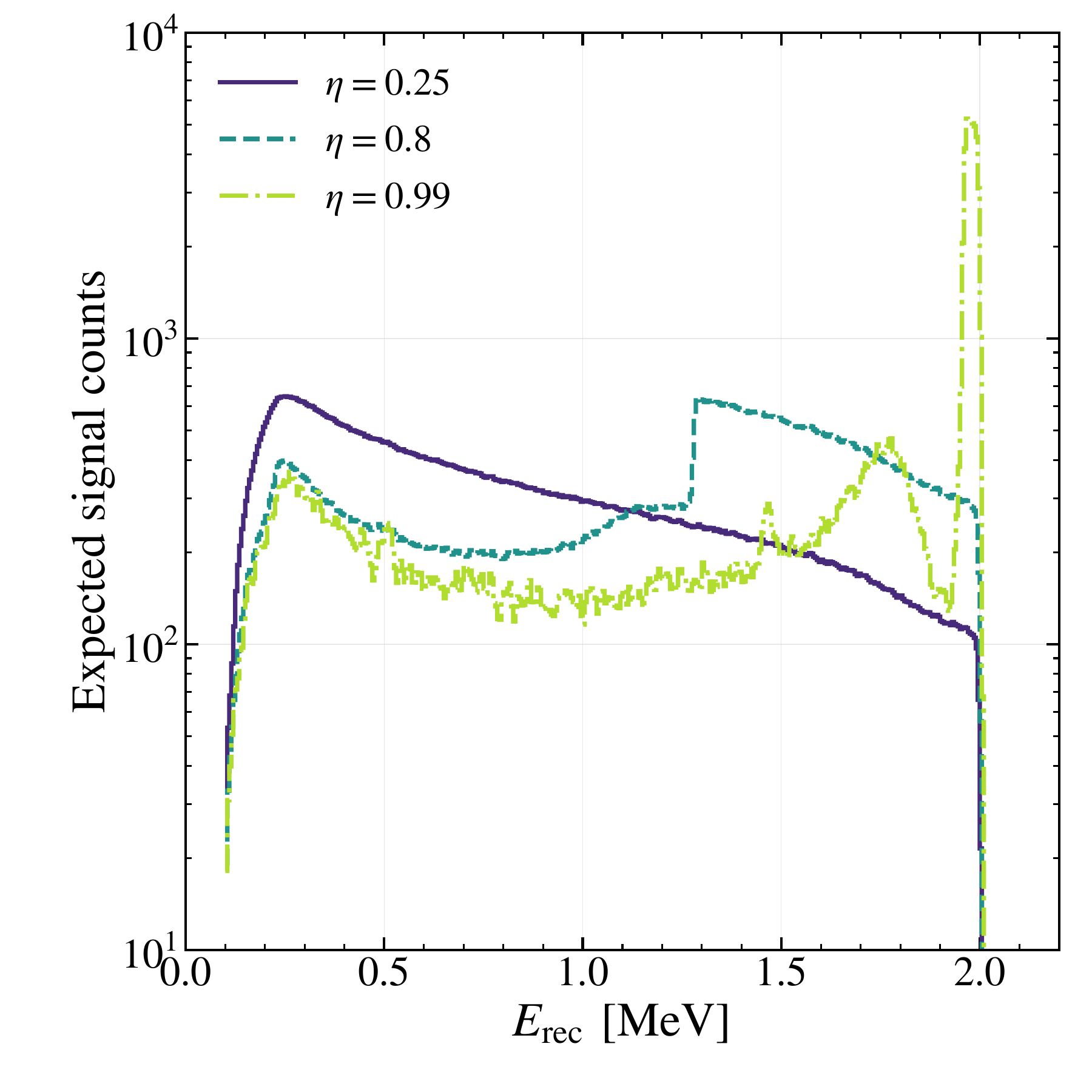}
 \caption{Photon spectra for $m_\chi=4$~MeV and three values of $\eta=m_a/m_\chi$. The left panel shows the photon yield per decay. The right panel shows the expected number of Galactic signal events per 5~keV bin for $\tau_\chi=10^{28}$~s in three months of COSI observations, before removing the background lines.}
 \label{fig:boxes}
\end{figure*}
In the limit $\eta\to0$, the photon spectrum extends from zero to $m_\chi/2$, while for $\eta\to1$ it approaches a monochromatic line. In the left panel of Fig.~\ref{fig:boxes}, we show the photon spectra for $m_\chi=4$~MeV and $\eta=0.25$, 0.80, and 0.99, corresponding to a broad, an intermediate-width, and a narrow box, respectively.

\subsection{Galactic photon flux}
\label{sec:galactic_flux}

In general, the photon signal from the cascade in Eq.~\eqref{eq:cascade} depends on the propagation of the intermediate ALP before its decay~\cite{Guo:2026six}. Assuming that the two-photon decay dominates the ALP width, the ALP lifetime in its rest frame is $\tau_a=64\pi/(g_{a\gamma\gamma}^2m_a^3)$. The corresponding decay length in the Galactic frame is
\begin{align}
\lambda_a=\frac{p_a}{m_a}\tau_a\simeq1.29\times10^{-4}~\mathrm{kpc}\,\frac{1-\eta^2}{2\eta}\left(\frac{10^{-10}~\mathrm{GeV}^{-1}}{g_{a\gamma\gamma}}\right)^2 \left(\frac{1~\mathrm{MeV}}{m_a}\right)^3.
\label{eq:decay_length}
\end{align}
At fixed $m_\chi$ and $g_{a\gamma\gamma}$, the ALP decay length scales as $(1-\eta^2)/\eta^4$. Therefore, decreasing the ALP mass broadens the photon box and increases the distance traveled by the ALP before its decay. In this work, we focus on the prompt-decay regime, in which the ALP decay length is sufficiently short that the spatial distribution of the photon emission follows that of the Galactic DM density. In this limit, the photon flux is independent of $g_{a\gamma\gamma}$ for fixed branching fractions. For a given ALP model, the validity of this approximation also depends on the allowed values of $g_{a\gamma\gamma}$, in particular those compatible with the constraints from SN~1987A~\cite{Jaeckel:2017tud,Muller:2023vjm}.

The differential photon flux from Galactic DM decay is then
\begin{equation}
I_\gamma(E,\Omega)=\frac{d^2\Phi_\gamma}{dE\,d\Omega}=\frac{1}{4\pi m_\chi\tau_\chi}\frac{dN_\gamma}{dE}D(\Omega),
\label{eq:flux}
\end{equation}
where
\begin{equation}
D(\Omega)=\int_{\rm l.o.s.}d\ell\,\rho_\chi(r(\ell,\Omega)).
\label{eq:Dfactor}
\end{equation}
We adopt a Navarro--Frenk--White (NFW) density profile~\cite{Navarro:1996gj},
\begin{equation}
\rho_\chi(r)=\frac{\rho_s}{(r/r_s)(1+r/r_s)^2},
\label{eq:NFW}
\end{equation}
with $r_s=20$~kpc. We fix $\rho_s$ by requiring $\rho_\chi(R_\odot)=0.4~{\rm GeV\,cm^{-3}}$ at the solar radius $R_\odot=8.2$~kpc. We integrate along each line of sight up to a distance of 300~kpc from the Sun. 

In addition to the Galactic contribution, DM decay at cosmological distances also gives rise to an approximately isotropic photon flux~\cite{Guo:2026six,Ibarra:2013cra}. Although its contribution can be sizable, cosmological redshift smooths the spectral edges and extends the photon spectrum towards lower energies. Since the main purpose of this work is to investigate how the sensitivity of COSI depends on the intrinsic width of the photon box, we restrict our analysis to the Galactic contribution.

\section{Signal and background spectra in COSI}
\label{sec:signal_bg}

We use three months of simulated observations from the fourth COSI Data Challenge (DC4)\footnote{As reported in the \href{https://github.com/cositools/cosi-data-challenges\#bug-report} {DC4 release notes}, the simulated exposure towards the Galactic center is lower than expected owing to an omission of the Earth's rotation in the spacecraft orientation file. The time-averaged fluxes of several variable sources also differ from their input values. Our projections are based on the exposure and background spectra provided by DC4.}~\cite{COSI_DC4,Martinez-Castellanos:2023gse}. The DC4 data products include the spacecraft orientation history, the instrument response and the simulated event samples for the individual background components.
\subsection{Signal prediction}
\label{sec:response}

For a DM mass $m_\chi$, mass ratio $\eta$, and lifetime $\tau_\chi$, the expected number of signal events in the $i$-th reconstructed-energy bin $\mathcal B_i$ is
\begin{align}
S_i(m_\chi,\eta,\tau_\chi)=\int_{\rm obs}dt\int_{4\pi}d\Omega_{\rm sky}\int dE\,I_\gamma(E,\Omega_{\rm sky}) V(t,\Omega_{\rm sky})\,R_i\bigl(E,\Omega_{\rm in}\bigr),
\label{eq:si_general}
\end{align}
where $I_\gamma$ is the Galactic photon intensity in Eq.~\eqref{eq:flux}. The DC4 orientation history determines the incident direction $\Omega_{\rm in}$ in the spacecraft frame for a photon arriving from $\Omega_{\rm sky}$ at time $t$. The visibility $V$ is zero when the Earth occults the line of sight and unity otherwise. The response $R_i$ gives the effective area for an incident photon of energy $E$ to be recorded in bin $i$.

In the prompt ALP decay regime, the intrinsic photon spectrum $dN_\gamma/dE_\gamma$ is independent of the sky direction $\Omega_{\rm sky}$. However, the detection efficiency and energy dispersion of COSI depend on the incident photon energy $E$ and direction $\Omega_{\rm in}$. For each reconstructed Compton event, the measured quantities include the reconstructed photon energy $E_{\rm rec}$, the Compton scattering angle $\phi$, and the direction of the scattered photon $\Omega_{\rm sc}$. The latter two determine the opening angle and axis of the Compton cone, respectively. The differential response for an unpolarized photon can be expressed as~\cite{Janowski:2025mji,Cosipy}
\begin{align}
\mathcal R(E_{\rm rec},\phi,\Omega_{\rm sc}\mid E,\Omega_{\rm in})= A_{\rm eff}(E,\Omega_{\rm in})\times p(E_{\rm rec},\phi,\Omega_{\rm sc}\mid E,\Omega_{\rm in}),
\label{eq:full_response}
\end{align}
where $A_{\rm eff}$ is the effective area and $p$ is the conditional probability density of the reconstructed quantities for a detected photon, normalized with respect to $dE_{\rm rec}\,d\phi\,d\Omega_{\rm sc}$.

Since we are interested in the sensitivity arising from the spectral features of the photon box, we perform an energy-only analysis. The corresponding response in reconstructed-energy bin $\mathcal B_i$ is obtained by integrating over both Compton angular variables,
\begin{align}
R_i(E,\Omega_{\rm in})
&=\int_{\mathcal B_i}dE_{\rm rec}\int d\phi\,d\Omega_{\rm sc}\,\mathcal R(E_{\rm rec},\phi,\Omega_{\rm sc}\mid E,\Omega_{\rm in})\nonumber\\
&=A_{\rm eff}(E,\Omega_{\rm in})\,P_i(E,\Omega_{\rm in}),
\label{eq:energy_response}
\end{align}
where $P_i$ is the conditional probability that a detected photon with incident energy $E$ and direction $\Omega_{\rm in}$ is reconstructed in energy bin $i$.

The continuum response provided by DC4~\cite{COSI_DC4,Cosipy} is tabulated in ten logarithmic incident-energy bins between 100~keV and 10~MeV. Such a coarse binning is insufficient to resolve narrow photon boxes. For instance, for $m_\chi=4$~MeV and $\eta=0.99$, the entire photon spectrum extends from 1960.2 to 2000~keV and falls within a single incident-energy bin of the tabulated response (1.585--2.512~MeV). Alternatively, one may perform dedicated Monte Carlo simulations using \texttt{MEGAlib}, as in the DM line search of Ref.~\cite{Anthony-Petersen:2026oxk}. This approach, however, requires computationally expensive detector simulations over a fine grid of incident photon energies. We therefore adopt the neural-network-based response approximation provided by DC4 for unbinned analyses~\cite{COSI_DC4,Janowski:2025mji,Cosipy}. Specifically, we use the unpolarized response model (\texttt{NFResponse} v1-01) implemented in \texttt{cosipy}. In this model, the angular dependence of the effective area $A_{\rm eff}$ is described by a spherical harmonic expansion, while the conditional probability density $p$ in Eq.~\eqref{eq:full_response} is approximated by a conditional normalizing flow trained on simulated events. This allows us to evaluate the detector response at arbitrary incident energies and directions within the range covered by the model.

Since the spatial distribution of the Galactic DM signal is independent of $m_\chi$ and $\eta$, it is convenient to calculate the response averaged over the Galactic DM distribution once for all mass combinations. Substituting Eq.~\eqref{eq:flux} into Eq.~\eqref{eq:si_general}, we obtain
\begin{equation}
S_i=\frac{\mathcal{D}_{\rm COSI}}{4\pi m_\chi\tau_\chi}\int dE\,\frac{dN_\gamma}{dE}\,\overline K_i(E),
\label{eq:si_folded}
\end{equation}
where $\mathcal{D}_{\rm COSI}\equiv \int_{4\pi}d\Omega\,D(\Omega)$ is the all-sky decay $D$ factor. The exposure for reconstructed-energy bin $i$, averaged over the Galactic DM distribution, is
\begin{align}
\overline K_i(E)=\frac{1}{\mathcal{D}_{\rm COSI}}
\int_{\rm obs}dt\int_{4\pi}d\Omega_{\rm sky}\,
D(\Omega_{\rm sky})V(t,\Omega_{\rm sky})\,
R_i(E,\Omega_{\rm in}),
\label{eq:kernel_continuous}
\end{align}
where $\Omega_{\rm in}=\Omega_{\rm in}(t,\Omega_{\rm sky})$ is determined by the spacecraft orientation at time $t$.

For a fixed direction on the sky, the incident direction in the spacecraft frame changes with time as COSI scans the sky. Since the detector response depends only on the photon energy and its incident direction in the spacecraft frame, we calculate the time spent in each incident direction, weighted by the Galactic DM distribution. We divide the sky into $72\times36$ equal-solid-angle pixels, uniformly spaced in Galactic longitude $\ell$ and $\sin b$, with central directions $\Omega_j$. In the spacecraft frame, we adopt the HEALPix grid of the DC4 continuum response with $N_{\rm side}=8$, corresponding to 768 pixels with central directions $\Omega_k$. The halo-averaged dwell time in spacecraft-frame pixel $k$ is
\begin{equation}
\overline T_k\simeq
\sum_j\frac{D_j\Delta\Omega_j}{\mathcal D_{\rm COSI}}
\int_{\rm obs}dt\,V(t,\Omega_j)
W_k[\Omega_{\rm in}(t,\Omega_j)],
\label{eq:averaged_dwell}
\end{equation}
where $D_j=D(\Omega_j)$ and $\Delta\Omega_j$ is the solid angle of sky pixel $j$. The weight $W_k$ accounts for the interpolation between neighboring HEALPix pixels in the spacecraft frame, with $\sum_k W_k=1$. The exposure in Eq.~\eqref{eq:kernel_continuous} can then be approximated by
\begin{equation}
\overline K_i(E)\simeq\sum_k\overline T_k A_{\rm eff}(E,\Omega_k)P_i(E,\Omega_k).
\end{equation}

\begin{figure*}[tbp]
 \centering
 \includegraphics[width=.485\textwidth]{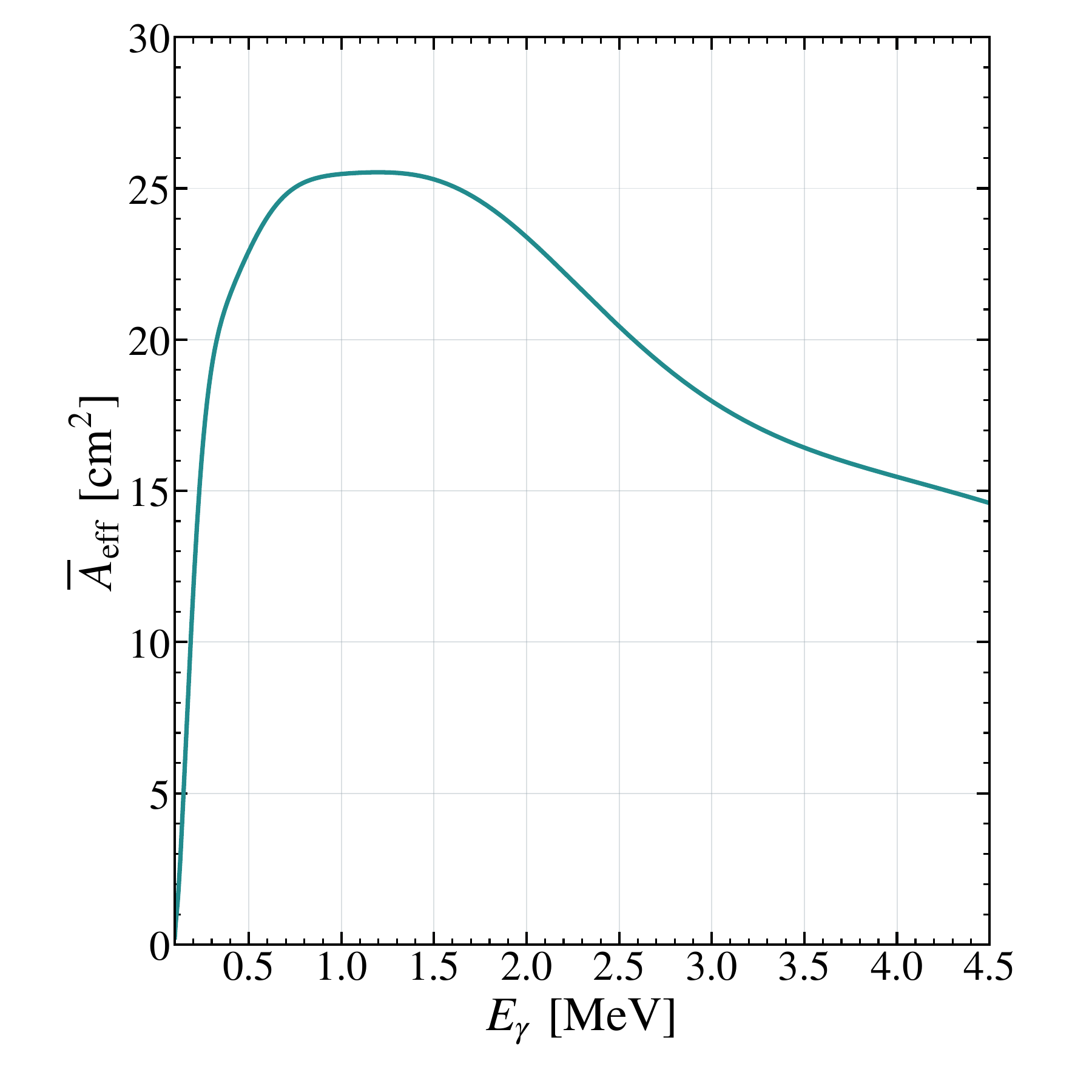}\hfill
 \includegraphics[width=.485\textwidth]{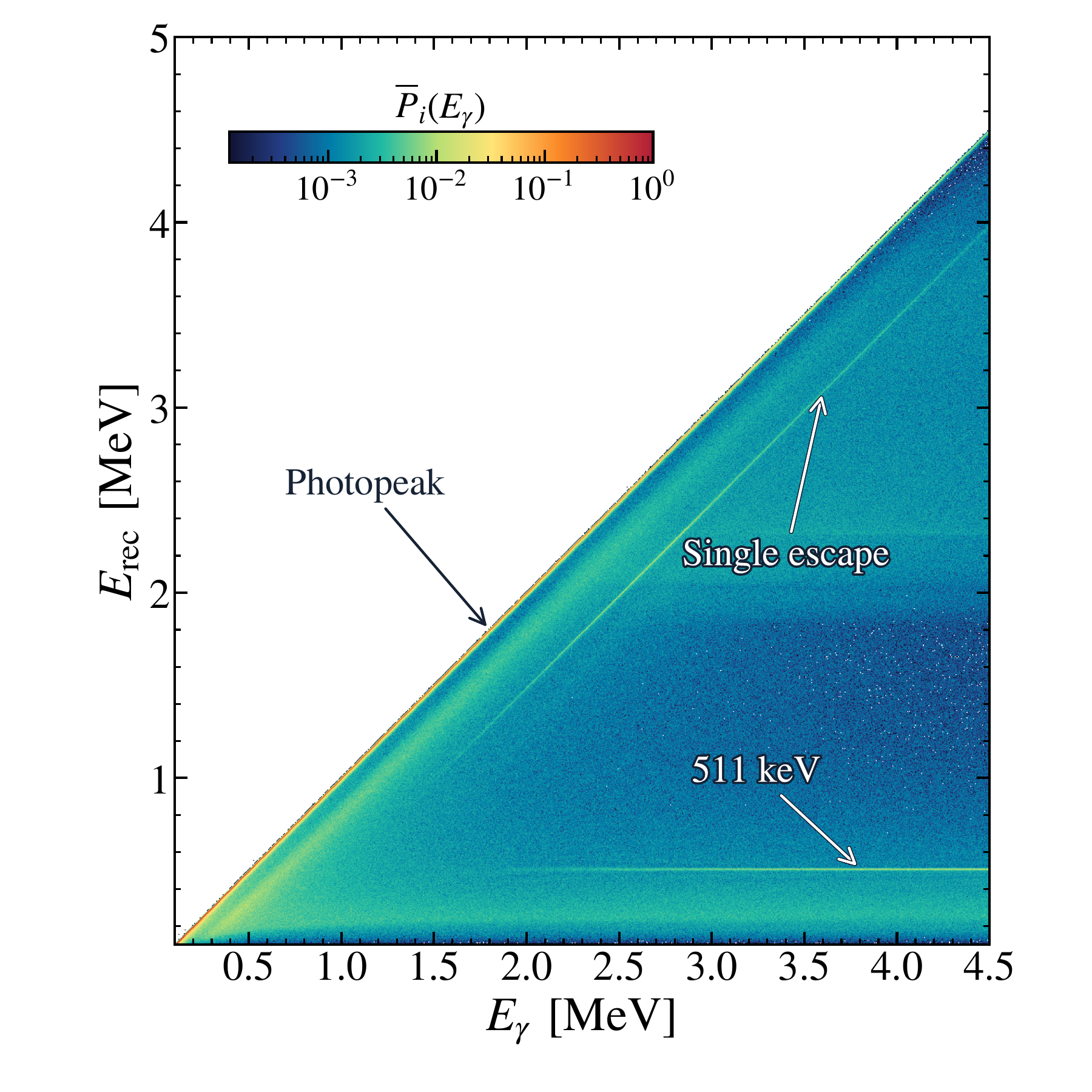}
 \caption{COSI response averaged over the Galactic DM distribution and the spacecraft orientation history. The left panel shows the effective area averaged over the time for which a line of sight is visible. The right panel shows the probability in reconstructed energy for an accepted photon of incident energy $E_\gamma$. The diagonal features correspond to full energy deposition and single escape. The horizontal feature is near 511~keV.}
 \label{fig:response}
\end{figure*}

To illustrate the energy dependence of the COSI response, we calculate the average effective area and the corresponding energy dispersion as
\begin{align}
 &\overline A_{\rm eff}(E)=\frac{\sum_k\overline T_k A_{\rm eff}(E,\Omega_k)}{\sum_k\overline T_k},\nonumber\\
 &\overline P_i(E)=\frac{\sum_k\overline T_k A_{\rm eff}(E,\Omega_k)P_i(E,\Omega_k)}{\sum_k\overline T_k A_{\rm eff}(E,\Omega_k)}.
 \label{eq:response_average}
\end{align}
Since the number of detected photons from each incident direction is proportional to $\overline T_k A_{\rm eff}(E,\Omega_k)$, we sample the incident directions according to these weights. For each sampled direction, we generate a reconstructed event using the conditional density in Eq.~\eqref{eq:full_response}. The fraction of events falling into energy bin $i$ then gives an estimate of $\overline P_i(E)$. As shown in the left panel of Fig.~\ref{fig:response}, the average effective area increases with the incident energy, reaches a maximum of about $25.5~{\rm cm^2}$ at 1.2~MeV, and then gradually decreases. The right panel shows the distribution of reconstructed photon energies as a function of the incident energy $E_\gamma$. The diagonal band at $E_{\rm rec}\simeq E_\gamma$ corresponds to the full-energy photopeak. Above the threshold for $e^+e^-$ pair production, the positron can annihilate with an electron, producing two photons of energy 511~keV each. The escape of one of these photons gives rise to a second band at $E_{\rm rec}\simeq E_\gamma-511$~keV, known as the single-escape peak. The horizontal band at $E_{\rm rec}\simeq511$~keV is associated with the detection of annihilation photons~\cite{Anthony-Petersen:2026oxk}. In addition, a considerable fraction of the incident photons deposit only part of their energy in the detector, giving rise to a continuum below the photopeak. Even an intrinsically narrow photon box can therefore produce an extended continuum in the reconstructed-energy spectrum.

For a reference lifetime of $\tau_{\rm ref}=10^{28}$~s, the expected number of signal events in reconstructed-energy bin $i$ is given by
\begin{align}
s_i(m_\chi,\eta)= S_i(m_\chi,\eta,\tau_{\rm ref}) \simeq\frac{2\mathcal{D}_{\rm COSI}}{4\pi m_\chi\tau_{\rm ref}\Delta E}\int_{E_{\rm lo}}^{E_+}dE\,\overline K_i(E).
 \label{eq:si}
\end{align}
We tabulate the response over the incident-energy range of 100--4500~keV in steps of 5~keV, with $2^{13}$ response samples at each energy. The reconstructed energies are binned from 100 to 5000~keV with a bin width of 5~keV. The lower integration bound is given by $E_{\rm lo}=\max(E_-,100~{\rm keV})$. For boxes with $E_-<100$~keV, we calculate only the contribution from photons above 100~keV while retaining the full intrinsic width $\Delta E$ in Eq.~\eqref{eq:si}. 

In the right panel of Fig.~\ref{fig:boxes}, we show the reconstructed signal spectra for $m_\chi=4$~MeV. For $\eta=0.99$, although all photons are emitted within 40~keV of 2~MeV, the reconstructed spectrum exhibits a pronounced peak accompanied by a low-energy continuum. For $\eta=0.80$, the box-like spectral feature is still visible after folding with the detector response. As $\eta$ further decreases to 0.25, the signal is distributed over a much wider energy range and the spectral features become less prominent.

\subsection{Background modeling}
\label{sec:background}

In gamma-ray line searches, the analysis is usually restricted to a narrow energy range around the line, where the background continuum can be described by simple functions, such as power laws or splines~\cite{Anthony-Petersen:2026oxk}. However, for a broad photon box, the signal may extend over an energy range of several hundred keV or even a few MeV, over which the spectral shapes and relative contributions of different background components can vary considerably. A simple phenomenological description of the total background may therefore be inadequate. We instead construct the background spectral templates from the simulated event samples provided in the COSI DC4~\cite{COSI_DC4}.

\begin{figure*}[tbp]
 \centering
 \includegraphics[width=.485\textwidth]{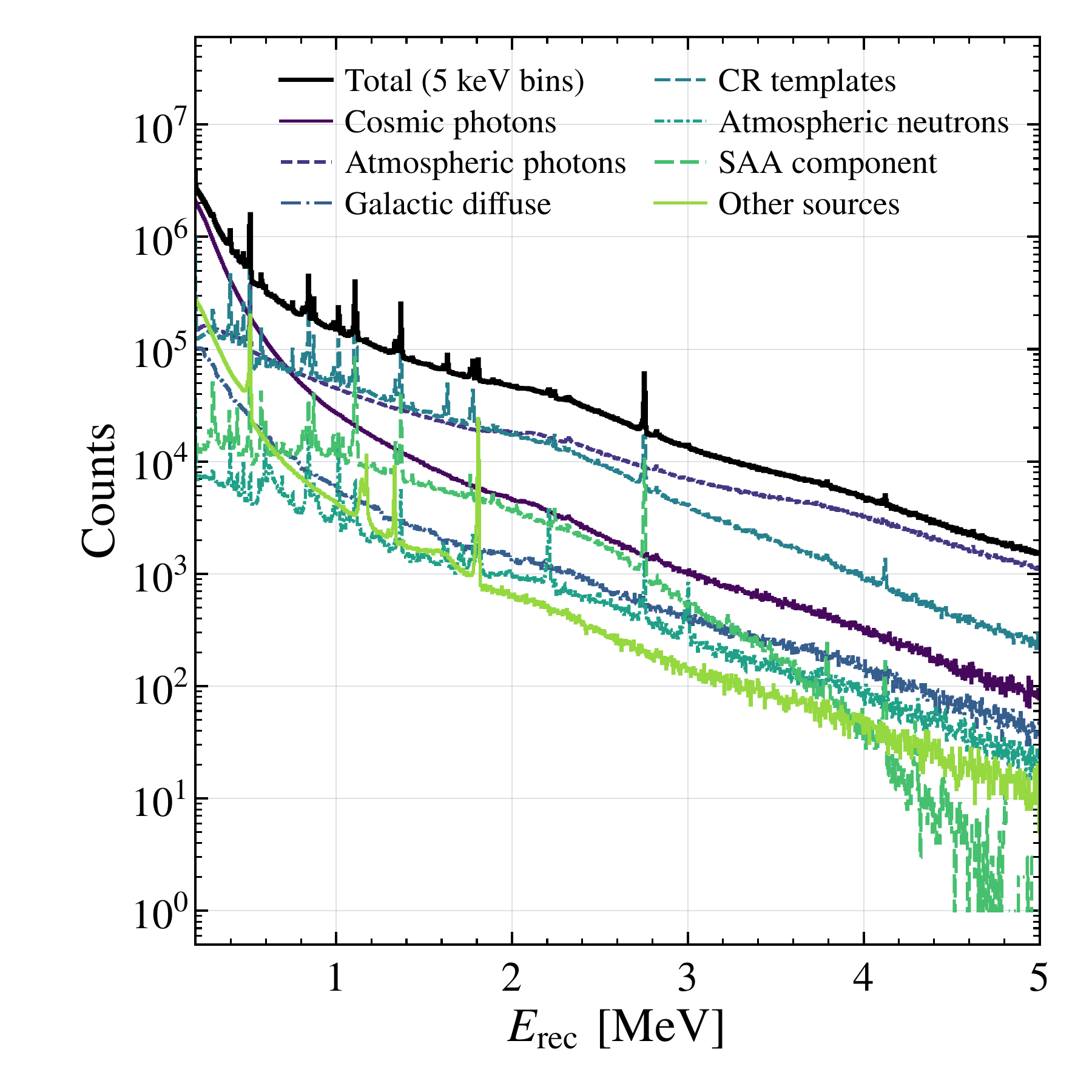}\hfill
 \includegraphics[width=.485\textwidth]{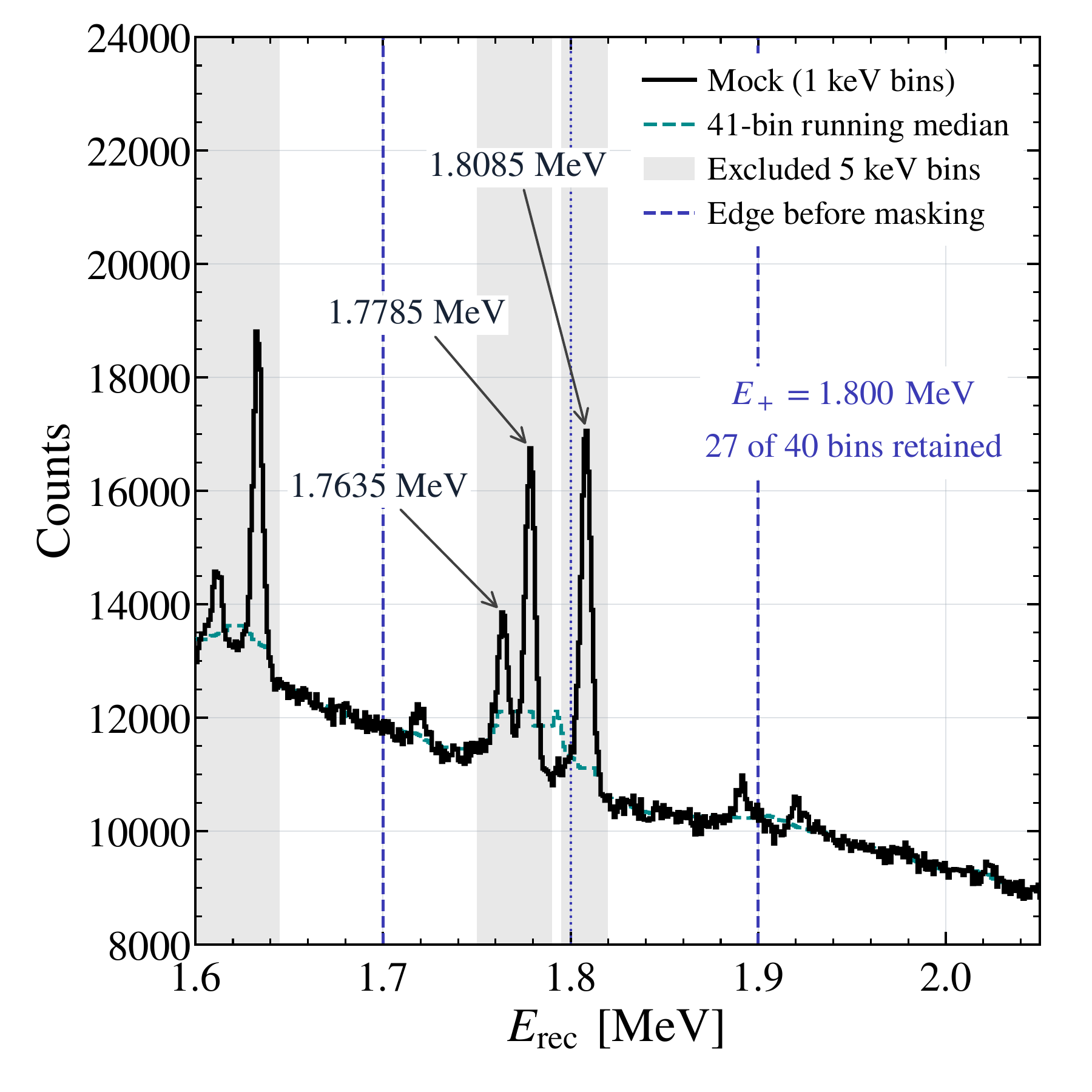}
 \caption{The left panel shows the simulated three-month background spectrum before the line selection. Several components are combined for display. The right panel shows the spectrum in 1~keV bins near $E_+=1.8$~MeV for $m_\chi=3.6$~MeV. The shaded regions indicate the intervals excluded around the three peaks. Of the 40 analysis bins of width 5~keV in the endpoint window, 27 remain after this selection.}
 \label{fig:mask}
\end{figure*}

The simulated background includes Galactic and extragalactic diffuse emission, atmospheric photons and neutrons, and charged-particle interactions in the spacecraft. These interactions produce both prompt events and radioactive nuclei whose subsequent decays give rise to instrumental lines~\cite{Gallego_2026}. We use the 12 background-component files and 71 astrophysical source files listed for the mock observation. The latter comprise 26 files from DC4 and 45 from DC3. Some of these sources, such as blazars, X-ray binaries, and gamma-ray bursts, exhibit considerable variability on the timescale of the simulated observation. Since we perform a time-integrated spectral analysis, we use the accumulated counts from each source over the entire three-month observation period. We bin their measured energies directly, without the reconstructed Compton angles. We group the 12 background components by physical origin into seven templates and the 71 source files into a further seven templates. Details of the background grouping are given in Appendix~\ref{app:groups}. We write the expected background counts as
\begin{equation}
 b_i(\boldsymbol{\alpha})=\sum_{k=1}^{14}\alpha_k B_{ki},
 \qquad \alpha_k\geq 0,
 \label{eq:cosi_background_counts}
\end{equation}
where $B_{ki}$ denotes the number of simulated events in  bin $i$ from group $k$, and $\alpha_k$ is the corresponding  normalization factor. When all $\alpha_k$ are set to unity, the sum of the 14 templates exactly reproduces the spectrum of the DC4 mock observation in each energy bin between 200 and 5000~keV. The total background spectrum and its individual contributions are shown in the left panel of Fig.~\ref{fig:mask}. Cosmic photons dominate the background at low energies, while atmospheric photons and cosmic-ray-induced events provide the dominant contributions at higher energies. Several prominent background lines are also visible on top of the continuum. 

\section{Statistical analysis}
\label{sec:statistical_analysis}
We consider DM masses between 1 and 9~MeV, corresponding to photon energies at the upper endpoint between 0.5 and 4.5~MeV. This allows us to study the spectrum on both sides of $E_+$ within the COSI energy range. For each DM mass, we vary $\eta$ from 0.25 to 0.90, and to study the transition from a box to a line-like spectrum, we also consider $\eta=0.92$, 0.94, 0.96, 0.97, 0.98, 0.985, and 0.99.
\subsection{Energy selection}
\label{sec:selection}

The relative intensities of the background lines and the underlying continuum may be poorly reproduced by the simulation. Since varying $\alpha_k$ in Eq.~\eqref{eq:cosi_background_counts} rescales both by the same factor, we exclude the energy bins around prominent background lines.

To identify prominent background lines, we rebin the simulated background spectrum into 1~keV bins and estimate the local continuum $b$ using a running median over 41 bins. We select bins satisfying $(n-b)/\sqrt{\max(b,1)}>8$, where $n$ is the number of events in the bin, and the denominator estimates the size of a Poisson fluctuation in the local continuum. To avoid counting the same line multiple times, we rank the selected bins in decreasing order of this statistic and retain peaks separated by more than 8~keV. We identify 36 peaks and exclude all 5~keV analysis bins whose centers lie within 12~keV of any selected peak. The resulting energy selection retains 803 of the original 960 bins. To illustrate the impact of the line selection on a narrow box, we consider $m_\chi=3.6$~MeV and $\eta=0.99$ in the right panel of Fig.~\ref{fig:mask}. The resulting photon spectrum extends from 1764.2 to 1800~keV, overlapping the excluded energy regions around several prominent background lines. Of the seven analysis bins with centers within the intrinsic box, only the one at 1792.5~keV is retained. The sensitivity to narrow boxes can therefore vary considerably as the DM mass changes, we examine the dependence of our results on the line selection criteria in Appendix~\ref{app:numerics}. 

The box spectrum exhibits a sharp cutoff at its upper endpoint. To investigate how much the inclusion of the remaining spectrum improves the lifetime sensitivity, we consider two energy selections.

\begin{itemize}
 \item \textit{Full}: we include all unmasked bins in the reconstructed-energy range of 200--5000~keV.

 \item \textit{Edge}: we restrict the analysis to the unmasked bins whose centers satisfy
 \begin{equation}
  |E_i-E_+|\leq100~{\rm keV},
  \label{eq:edge}
 \end{equation}
 where $E_i$ is the central reconstructed energy of the $i$-th bin and $E_+$ is the upper endpoint of the intrinsic photon spectrum.
\end{itemize}
We choose a window of $\pm100$~keV around $E_+$ to cover the entire intrinsic photon spectrum for $\eta=0.99$ over the DM mass range considered here. Even at $m_\chi=9$~MeV, the intrinsic width of the box is only $89.55$~keV. However, owing to the energy dispersion of COSI, a considerable fraction of photons can be reconstructed below this window even for such narrow boxes. The Full analysis therefore allows us to exploit both the low-energy part of the intrinsic box spectrum and the photons reconstructed at energies below their incident energies.

\subsection{Likelihood construction and baseline sensitivity}
\label{sec:likelihood}
For a given DM mass $m_\chi$ and mass ratio $\eta$, the expected number of events in the $i$-th reconstructed-energy bin is
\begin{equation}
 \mu_i(A,\boldsymbol{\alpha})=A s_i(m_\chi,\eta)+b_i(\boldsymbol{\alpha}),\qquad
 A=\frac{\tau_{\rm ref}}{\tau_\chi},
 \label{eq:total_counts}
\end{equation}
where $s_i$ and $b_i$ are given in Eqs.~\eqref{eq:si} and \eqref{eq:cosi_background_counts}, respectively. We construct the binned Poisson likelihood
\begin{equation}
 \mathcal L_{\mathcal I}(A,\boldsymbol{\alpha})
 =\prod_{i\in\mathcal I}{\rm Pois}\bigl(n_i\mid\mu_i(A,\boldsymbol{\alpha})\bigr),
 \label{eq:likelihood}
\end{equation}
where $n_i$ is the number of events in bin $i$ and $\mathcal I$ denotes the set of bins included in the fit. To obtain the projected sensitivity of COSI in the absence of a DM signal, we adopt a background-only Asimov data set~\cite{Cowan:2010js,CTA:2020qlo},
\begin{equation}
 n_i^{\rm A}=b_i(\boldsymbol{1})=\sum_{k=1}^{14}B_{ki}.
 \label{eq:asimov}
\end{equation}
Throughout this work, we quantify the sensitivity of COSI by the expected 95\% C.L. lower limit on the DM lifetime under the background-only hypothesis. We consider two treatments of the background.
\begin{itemize}
 \item In \textit{B0}, we fix all 14 background normalizations at $\alpha_k=1$.

 \item In \textit{B1}, we allow them to vary independently, subject to $\alpha_k\geq0$.
\end{itemize}
In both cases, we keep the spectral shape of each component fixed to that obtained from the simulation. We adopt Full with B1 as our baseline analysis.

We obtain the upper limit on $A$ using the one-sided profile likelihood ratio~\cite{Cowan:2010js}
\begin{equation}
 q(A)=
 \begin{cases}
 -2\ln\displaystyle\frac{\mathcal L_{\mathcal I}(A,\widehat{\boldsymbol{\alpha}}_A)}
 {\mathcal L_{\mathcal I}(\widehat A,\widehat{\boldsymbol{\alpha}})},& A\geq\widehat A,\\[5pt]
 0,& A<\widehat A,
 \end{cases}
 \label{eq:profile_likelihood}
\end{equation}
where $\widehat{\boldsymbol{\alpha}}_A$ denotes the background normalization factors that maximize the likelihood at a given value of $A$, and $(\widehat A,\widehat{\boldsymbol{\alpha}})$ are the global best-fit parameters. For the background-only Asimov data set, a global maximum is attained at $A=0$ and $\boldsymbol{\alpha}=\boldsymbol{1}$. In B0, the background normalizations are fixed and no profiling is performed. We adopt the asymptotic criterion $q(A_{95})=2.71$ to obtain the nominal one-sided 95\% C.L. upper limit on the signal amplitude, which gives the corresponding lower limit on the DM lifetime $\tau_\chi^{95}=\tau_{\rm ref}/A_{95}$.

We generate 1000 background-only pseudoexperiments to estimate the effect of statistical fluctuations in the background on the projected limits for each of the three representative mass ratios, $\eta=0.25$, 0.80, and 0.99, at DM masses between 1 and 9~MeV. In each pseudoexperiment, the number of events in each energy bin is independently drawn from a Poisson distribution with mean $n_i^{\rm A}$. We then derive the lower limit on $\tau_\chi$ following the same procedure as for the Asimov data set, allowing the background normalizations to vary independently. For each realization, we perform both the Full and Edge analyses using the same simulated data. The background templates and the energy intervals excluded around background lines are kept unchanged throughout the pseudoexperiments.

\begin{figure*}[tbp]
 \centering
 \includegraphics[width=.98\textwidth]
 {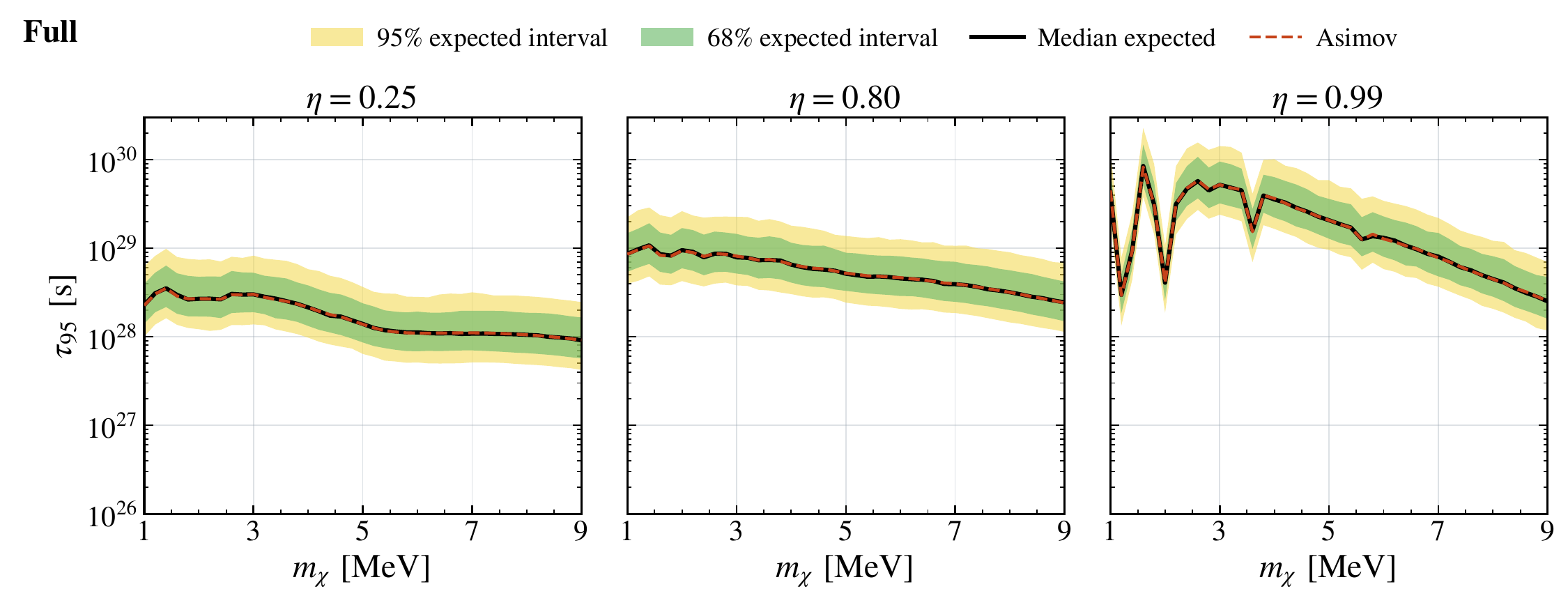}
 \par\smallskip
 \includegraphics[width=.98\textwidth]
 {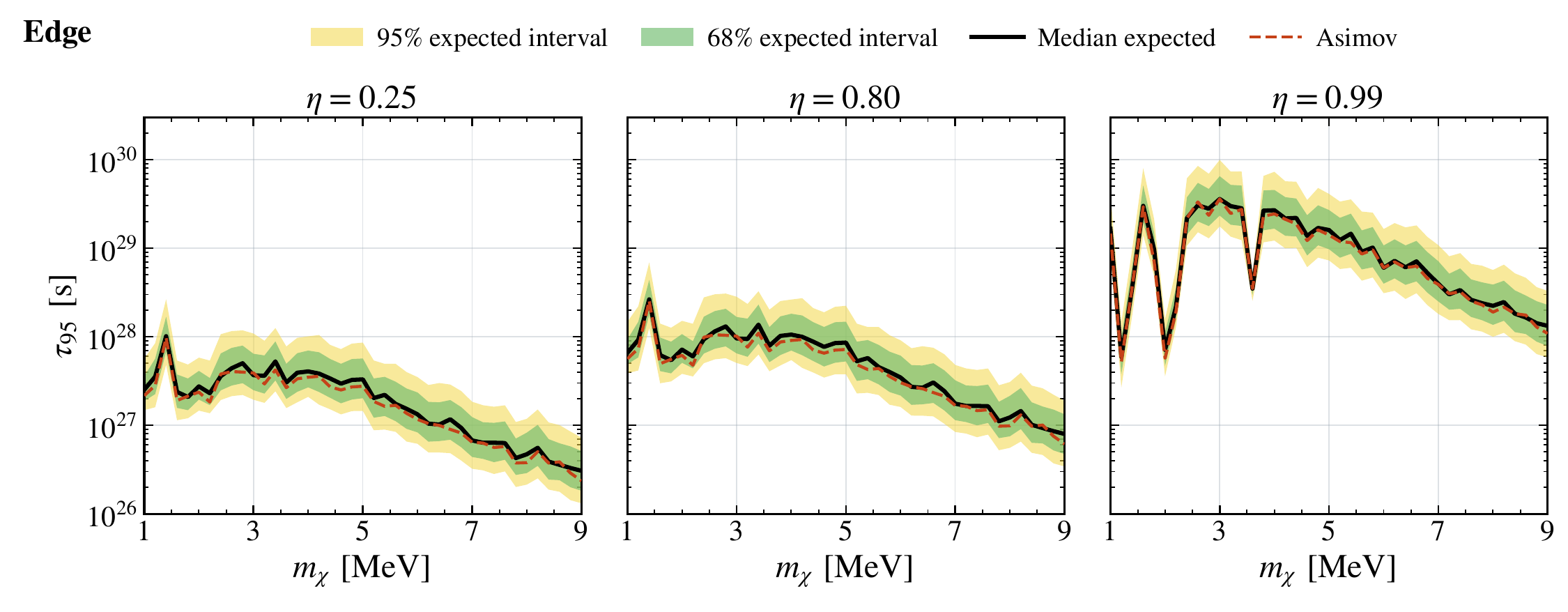}
 \caption{
 Expected 95\% C.L. lower limits on the DM lifetime for three months of COSI observations as a function of $m_\chi$. The upper and lower panels correspond to the Full and Edge analyses, respectively, with the background normalizations allowed to vary independently (B1). From left to right, we take $\eta=0.25$, 0.80, and 0.99. The solid black and dashed red curves show the median expected limits from 1000 background-only pseudoexperiments and the limits obtained from the Asimov data set. The green and yellow bands indicate the expected $1\sigma$ and $2\sigma$ ranges, respectively.
 }
 \label{fig:cosi_lifetime}
\end{figure*}

As shown in the upper panels of Fig.~\ref{fig:cosi_lifetime}, the Asimov limits agree well with the median limits obtained from the pseudoexperiments for the Full analysis. For Edge, the Asimov limits are generally slightly weaker, although they remain within the central 68\% intervals over the entire mass range. Since the Edge analysis is restricted to a narrow energy interval around $E_+$, fewer energy bins are available to constrain the normalizations of the 14 background components. Statistical fluctuations can therefore have a larger impact on the fitted background normalizations, some of which may reach their lower bound at zero. In this case, the profile likelihood can deviate from the quadratic approximation underlying the Asimov estimate of the median expected limit~\cite{Cowan:2010js}.

At a given DM mass, the projected lifetime limits can differ by more than an order of magnitude for the three values of $\eta$. Even for $\eta=0.25$, where no pronounced peak is visible in the reconstructed spectrum (see Fig.~\ref{fig:boxes}), the Full analysis can probe DM lifetimes of order $10^{28}$~s throughout the mass range considered here. Increasing $\eta$ to 0.80 improves the sensitivity by a factor of a few over most of this range. The strongest limits are generally obtained for $\eta=0.99$, for which the photon spectrum approaches a monochromatic line.

The dependence on $\eta$ is even more pronounced in Edge, since a larger fraction of the signal falls outside the endpoint window for broader boxes. For instance, at $m_\chi=4$~MeV, increasing $\eta$ from 0.25 to 0.99 strengthens the lifetime limit by more than an order of magnitude in Full and by nearly two orders of magnitude in Edge.

The sensitivity varies rather smoothly with $m_\chi$ for the broad and intermediate-width boxes, whereas several pronounced dips appear for $\eta=0.99$. These dips arise mainly from the removal of prominent background lines discussed in Sec.~\ref{sec:selection}. The lower panels show more pronounced variations with $m_\chi$ for all three mass ratios. As the narrow Edge window moves across prominent background lines, both the number and the location of the unmasked bins change, making the sensitivity more susceptible to local features in the background spectrum.

Towards larger DM masses, the sensitivity generally decreases for all three mass ratios. For a fixed DM lifetime, the number of DM particles per unit volume decreases as $1/m_\chi$, as reflected in Eq.~\eqref{eq:flux}. In addition, the width of the box increases linearly with $m_\chi$ at fixed $\eta$, spreading the photons over a wider energy interval. The decrease in the effective area and in the fraction of events near the photopeak at higher incident energies, as shown in Fig.~\ref{fig:response}, further reduces the sensitivity, especially when $\eta$ is close to 1.

\subsection{Impact of energy selection and background uncertainties}
\label{sec:gain}

To quantify how much the bins outside the endpoint window contribute to the projected lifetime limit, we define
\begin{equation}
 G=\frac{\tau_{\chi,\rm Full}^{95}}{\tau_{\chi,\rm Edge}^{95}}
  =\frac{A_{95}^{\rm Edge}}{A_{95}^{\rm Full}},
 \label{eq:sensitivity_gain}
\end{equation}
where the background normalizations are allowed to vary independently in both fits (B1). We use the background-only Asimov data set throughout this subsection. Each additional bin contributes a nonnegative term to the Poisson deviance at fixed $A$ and $\boldsymbol{\alpha}$. Minimizing over the same set of background normalizations therefore gives $q_{\rm Full}(A)\geq q_{\rm Edge}(A)$ and hence $G\geq1$.

\begin{figure*}[tbp]
 \centering
\includegraphics[width=0.485\textwidth]{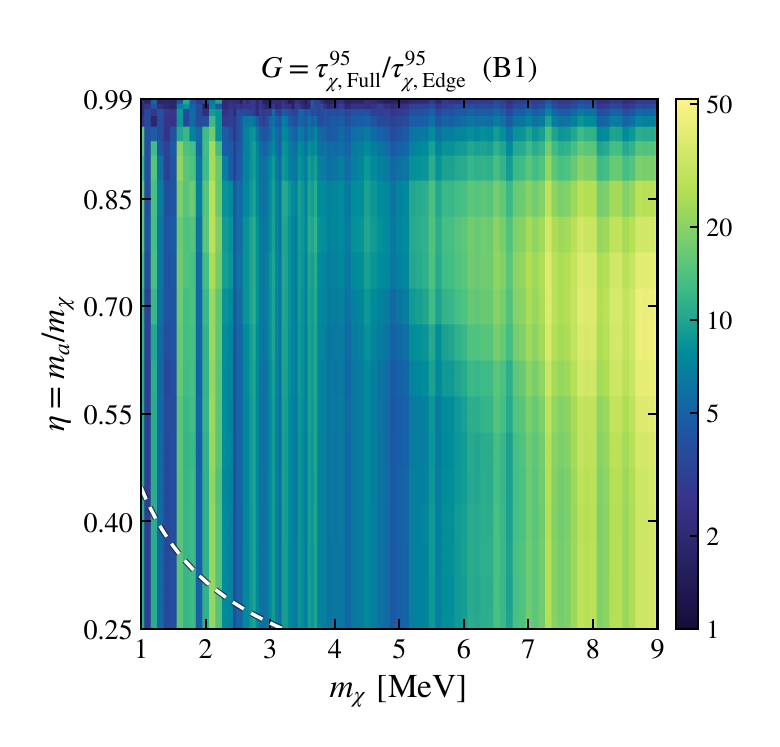}
\hfill
\includegraphics[width=0.485\textwidth]{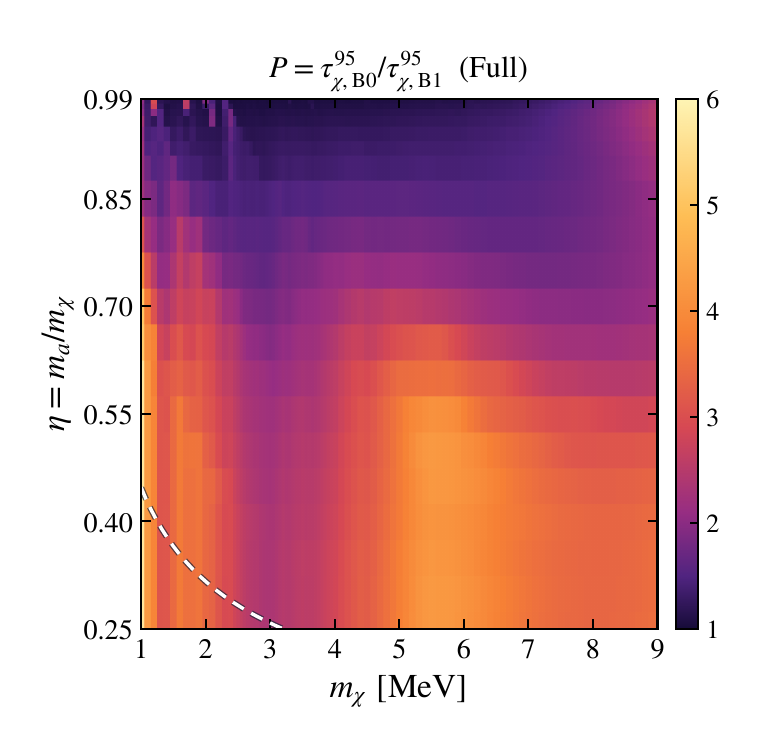}
 \caption{Ratios of projected lifetime limits for three months of COSI observations with the background-only Asimov data set. The left panel shows the gain $G$ from extending the fit from Edge to Full in B1. The right panel shows the factor $P$ by which allowing the background normalizations to vary weakens the Full limit. The white dashed curves indicate $E_-=100$~keV. Below these curves, part of the intrinsic box lies outside the incident-energy grid.}
 \label{fig:cosi_gain}
\end{figure*}

The left panel of Fig.~\ref{fig:cosi_gain} shows $G$ in the $(m_\chi,\eta)$ plane. The gain ranges from 1.0 to 51.0 in our scan and is generally smallest for nearly degenerate DM and ALP masses. For $\eta=0.99$, the entire box lies within 100~keV of $E_+$ before energy dispersion. When the peak survives the removal of background lines, the bins near $E_+$ provide most of the sensitivity. The bins outside Edge still contain photons reconstructed below the peak and help constrain the background underneath it.

The largest gains occur at high DM masses for $\eta\simeq0.7$. At fixed $\eta$, the box width increases linearly with $m_\chi$, whereas the width of the Edge window remains unchanged. Once $\Delta E>100$~keV, only a fraction $100~{\rm keV}/\Delta E$ of the photons are emitted within this window. Moreover, as shown in Fig.~\ref{fig:response}, the probability of full energy deposition decreases at higher incident energies. Even photons emitted close to $E_+$ can therefore be reconstructed well below the endpoint window. As a result, the Edge analysis misses an increasing fraction of the signal at large DM masses.

Naively, the broadest boxes get the largest gain. At $m_\chi\simeq8$~MeV, however, $G$ increases from $\mathcal{O}(1)$ to $\sim40$ as $\eta$ decreases from 0.99 to 0.70, and then falls some values at $\eta=0.25$. Even for the broadest box, $E_-=250$~keV lies above the 200~keV analysis threshold. As we show below, the decrease in $G$ arises mainly from the difficulty of distinguishing the broad continuum from the background in Full.

At lower DM masses, the gain is generally smaller, since the box is narrower at a given $\eta$ and a larger fraction of the photons are reconstructed near their incident energies. Nevertheless, several narrow vertical bands with $G\gtrsim10$ are visible in the left panel of Fig.~\ref{fig:cosi_gain}. These bands occur when the endpoint window overlaps several prominent background lines. For instance, at $m_\chi\simeq2$~MeV and $\eta=0.80$, the gain can reach $\sim30$. In this case, a large fraction of the bins in Edge are removed by the line mask, leaving few bins to constrain the background normalizations. Since the upper endpoint depends only on $m_\chi$, the same bins are excluded for different values of $\eta$, giving rise to the vertical bands in the figure.\footnote{In some of these windows, a sufficiently weak DM signal can be fully compensated by varying the background normalizations. The resulting limits are particularly sensitive to the nonnegativity constraints on these normalizations. We retain the nominal criterion $q(A_{95})=2.71$ for comparison, although its coverage has not been verified in these cases.}
To study how the freedom to vary the background normalizations
affects the lifetime limit, we keep the Full energy selection and
define
\begin{equation}
 P=\frac{\tau_{\chi,\rm Full,B0}^{95}}{\tau_{\chi,\rm Full,B1}^{95}}
  =\frac{A_{95}^{\rm Full,B1}}{A_{95}^{\rm Full,B0}}.
 \label{eq:penalty}
\end{equation}
For the background-only Asimov data, B0 and B1 attain the same maximum likelihood at $A=0$. Since the B0 choice $\alpha_k=1$ is allowed in B1 at any trial $A$, profiling can only reduce $q(A)$ or leave it unchanged. It follows that $P\geq1$.

In the right panel of Fig.~\ref{fig:cosi_gain}, we find that $P$ ranges from 1.0 to 6.0. The smallest values occur for nearly degenerate DM and ALP masses over much of the range $m_\chi\simeq2$--$6$~MeV. In this region, most of the sensitivity comes from a narrow feature near $E_+$. A decrease in the background normalizations large enough to compensate for the signal near $E_+$ would underestimate the counts in the neighboring bins, where the signal is much weaker. Even for $\eta=0.99$, $P$ increases from close to unity at $m_\chi=4$~MeV to about 2 at $m_\chi=9$~MeV, this is because at higher energies, fewer photons deposit their full energy in the detector, and the resulting low-energy continuum is more easily accommodated by the background fit.

Large values of $P$ occur at large $m_\chi$ and small $\eta$ as can be seen from the right panel of Fig.~\ref{fig:cosi_gain}. For $m_\chi\simeq5$--$9$~MeV and $\eta\lesssim0.4$, allowing the background normalizations to vary weakens the projected lifetime limits by a factor of about 3--4. As $\eta$ decreases at fixed $m_\chi$, the box becomes broader and its height decreases as $1/\Delta E$. While a change in the overall normalization of the signal alone would leave $P$ unchanged, the broader photon spectrum can be more easily reproduced by a combination of the background components.

At lower DM masses, $P$ is generally smaller, since the box is narrower at a given $\eta$ and its spectral features are better preserved after energy dispersion. For small $\eta$, $P$ increases again and exceeds 4 as $m_\chi$ approaches 1~MeV. In this region, the lower endpoint falls below the analysis threshold of 200~keV. Moreover, at $m_\chi=1$~MeV, the upper endpoint lies at 500~keV, close to the prominent 511~keV background line. The removal of the bins around this line makes it more difficult to determine the background continuum across the upper endpoint.

Several isolated regions of enhanced $P$ are also visible at low DM masses for $\eta\simeq1$. As in the case of $G$, these features are associated with the removal of prominent background lines. For instance, we find that at $m_\chi=1.2$~MeV and $\eta=0.99$, the narrow box overlaps the background line at 596.5~keV. After the line selection, much of the remaining signal is distributed over a broad continuum below the box and can be more easily accommodated by varying the background normalizations.

The increase in $P$ for broad boxes also explains the behavior of $G$ at large $m_\chi$. As $\eta$ decreases, more photons are emitted below the endpoint window, favoring the Full analysis. For sufficiently broad boxes, however, much of the additional continuum can be accommodated by varying the background normalizations. The gain therefore reaches a maximum at intermediate values of $\eta$. When we fix the background normalizations, we find instead that the broadest boxes benefit most from extending the fit in this mass range.

\subsection{Effect of finite background template statistics}
\label{sec:bb}

In B1, we allow the normalization of each background component to vary, while fixing its spectral shape to that obtained from the DC4 simulation. For a component with few simulated events, statistical fluctuations from bin to bin can appreciably affect this shape. In the pseudoexperiments shown in Fig.~\ref{fig:cosi_lifetime}, only the observed counts fluctuate. We now examine how the projected lifetime limits change when the background templates themselves are also subject to statistical fluctuations.

We use the Barlow--Beeston (BB) method~\cite{barlow1993fitting} and restrict the comparison to Full. We assume that the background simulation and the observation each correspond to three months of exposure. Let $M_{ki}$ be the number of simulated events from component $k$ in bin $i$. In B1, we use $\alpha_k M_{ki}$ as the expected contribution of this component to the observation. In BB, we instead fit its underlying mean $\theta_{ki}$ at unit normalization, using $M_{ki}$ to constrain it. The joint likelihood is
\begin{align}
 \mathcal L_{\rm BB}(A,\boldsymbol{\alpha},\boldsymbol{\theta})
 &=\prod_{i\in{\rm Full}}{\rm Pois}\!\left(n_i\,\middle|\,
 A s_i+\sum_k\alpha_k\theta_{ki}\right)\nonumber\\
 &\quad\times\prod_{i\in{\rm Full}}\prod_k
 {\rm Pois}\!\left(M_{ki}\,\middle|\,\theta_{ki}\right).
 \label{eq:bb}
\end{align}
The first factor compares the predicted signal and background with the observed spectrum. The second constrains the shape of each background component through the simulated counts in individual bins. Thus a change in $\alpha_k$ rescales the entire component in the observation, whereas a change in $\theta_{ki}$ affects only bin $i$ and must also be consistent with the simulation.

For each trial signal amplitude $A$, we first maximize Eq.~\eqref{eq:bb} over $\theta_{ki}\geq0$ in each bin at fixed $\boldsymbol{\alpha}$. We then maximize the resulting likelihood over the 14 normalizations $\alpha_k\geq0$ common to all bins. Using this profile likelihood in Eq.~\eqref{eq:profile_likelihood}, we obtain $A_{95}$ and hence the lower limit on $\tau_\chi$ as in B1.

We take the three-month DC4 counts $B_{ki}$ in Eq.~\eqref{eq:cosi_background_counts} as the nominal means for both samples. For the background-only Asimov data, we set $M_{ki}=B_{ki}$ and $n_i=b_i^0\equiv\sum_k B_{ki}$. We also generate 1000 background-only pseudoexperiments, drawing the template and observation counts independently,
\begin{equation}
 M_{ki}\sim{\rm Pois}(B_{ki}),\qquad
 n_i\sim{\rm Pois}(b_i^0).
 \label{eq:split_toys}
\end{equation}
For each realization, we fit the same $n_i$ and $M_{ki}$ with both methods, keeping the 803 bins of the baseline analysis. At each of the 97 DM masses and for $\eta=0.25$, 0.80, and 0.99, we compare the two lifetime limits through their ratio
\begin{equation}
 R_{\rm MC}=\frac{\tau_{\chi,\rm BB}^{95}}{\tau_{\chi,\rm B1}^{95}}.
 \label{eq:rmc}
\end{equation}

\begin{figure*}[tbp]
 \centering
 \includegraphics[width=.485\textwidth]{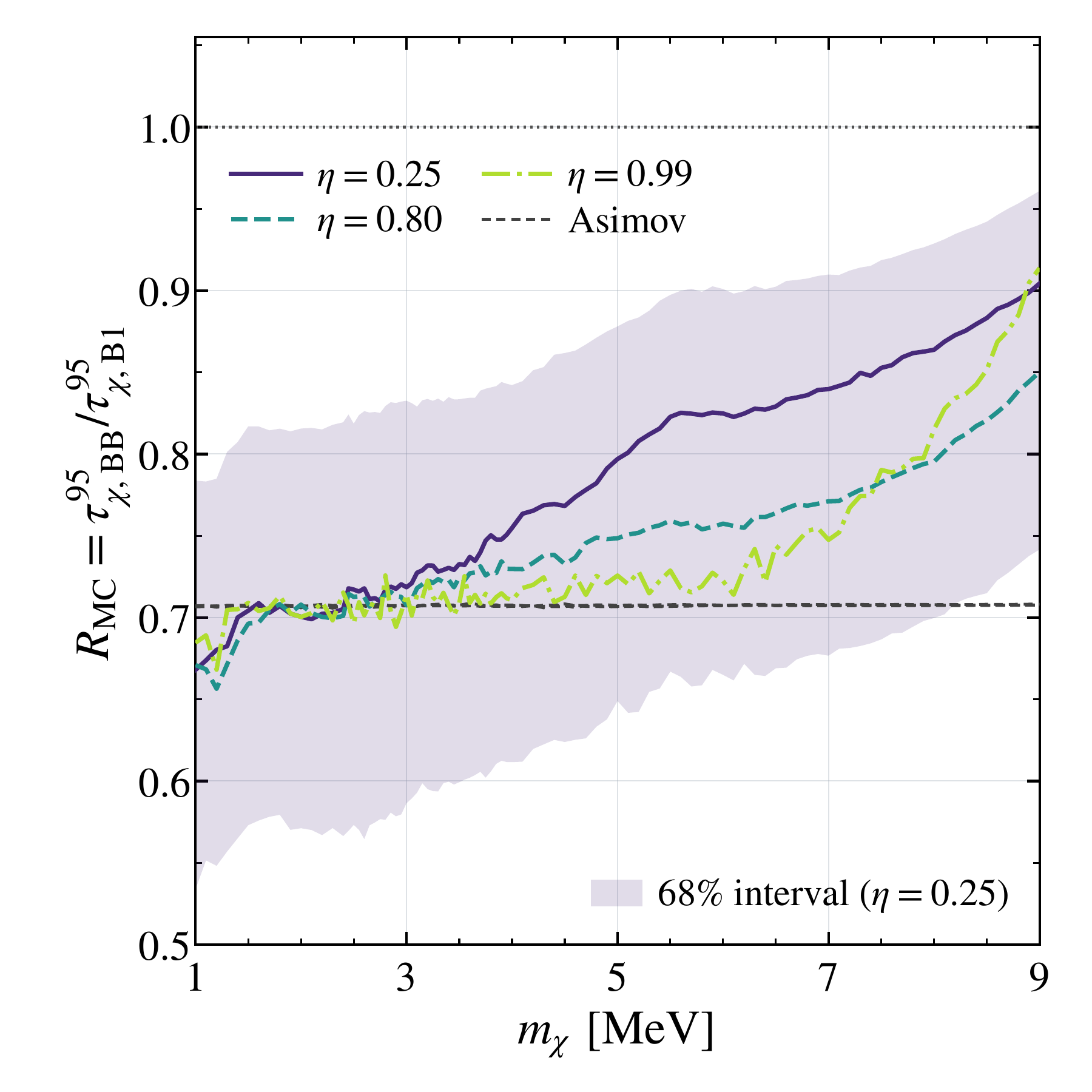}\hfill
 \includegraphics[width=.485\textwidth]{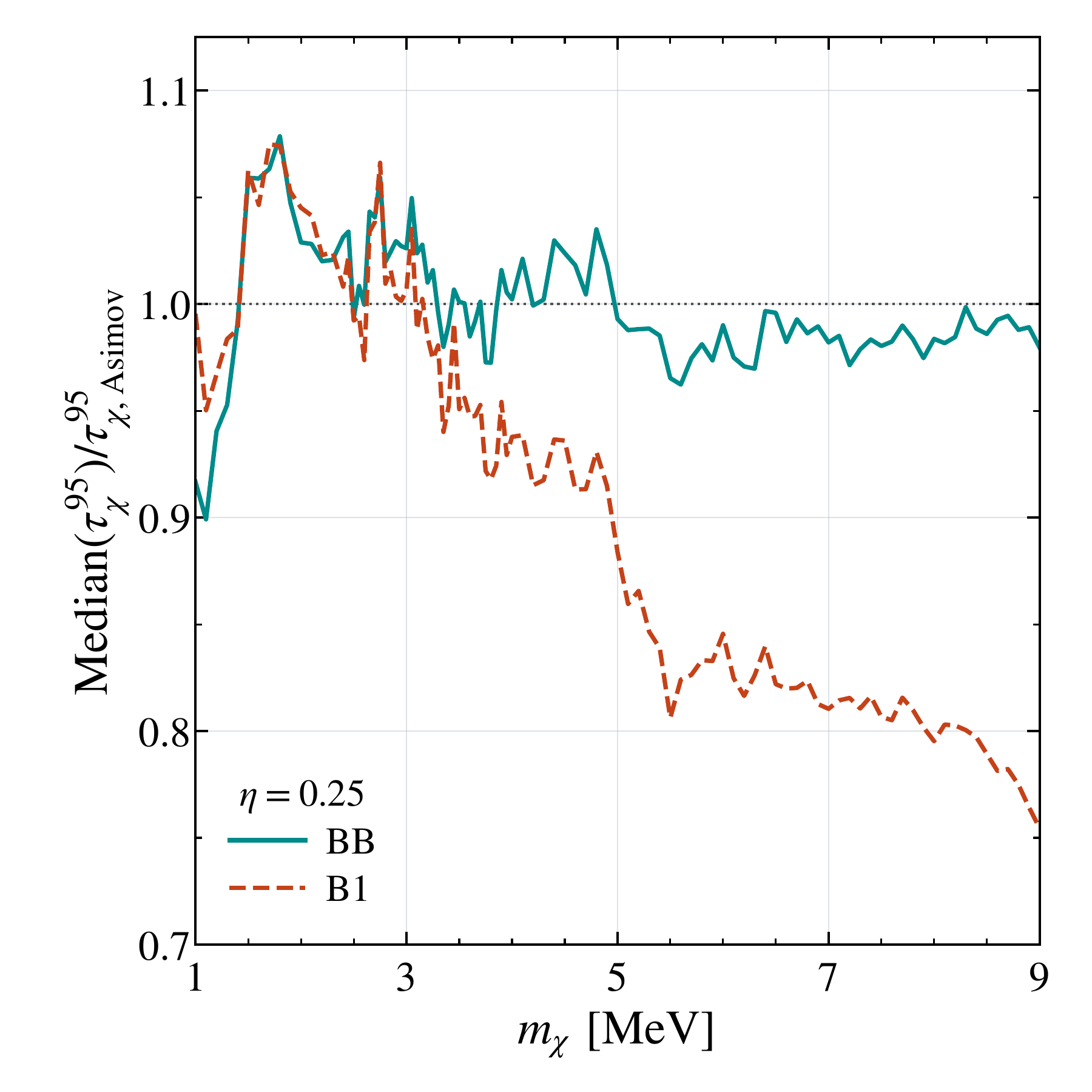}
 \caption{Effect of finite background template statistics on the projected 95\% C.L. lower limits on the DM lifetime for three months of COSI observations with the Full energy selection. The left panel shows the median of $R_{\rm MC}$ over 1000 background-only pseudoexperiments for each of the three representative mass ratios. The shaded region indicates the central 68\% interval for $\eta=0.25$. The gray dashed curves show the nearly coincident Asimov results for the three mass ratios. For $\eta=0.25$, the right panel shows the median lifetime limit divided by the corresponding Asimov limit for each method.}
 \label{fig:bb}
\end{figure*}

As shown in the left panel of Fig.~\ref{fig:bb}, the Asimov lifetime limit in BB is about $71\%$ of that in B1 for all three mass ratios. This nearly constant factor follows from the equal exposures assumed here. At the nominal background normalizations, the observation and the simulation each contribute a variance $b_i^0$ to their difference,
\begin{equation}
 {\rm Var}\!\left(n_i-\sum_k M_{ki}\right)=2b_i^0.
 \label{eq:split_variance}
\end{equation}
In the quadratic approximation to the background-only Asimov likelihood, we obtain $q_{\rm BB}(A)\simeq q_{\rm B1}(A)/2$, even after profiling the background normalizations, as derived in Appendix~\ref{app:bb_quadratic}. Consequently, the expected lifetime limits satisfy
$\tau_{\chi,\rm BB}^{95}/\tau_{\chi,\rm B1}^{95}
\simeq1/\sqrt{2}\simeq0.707$,
in agreement with the Asimov results in Fig.~\ref{fig:bb}. The median values of $R_{\rm MC}$ are close to the Asimov expectation at low DM masses and gradually approach unity as $m_\chi$ increases. To understand this behavior, we show in the right panel the median lifetime limit normalized to the corresponding Asimov limit for each method, taking $\eta=0.25$ as an example. While the median BB limit remains close to its Asimov value over most of the DM mass range, the B1 limit becomes increasingly weaker at large DM masses. The increase in $R_{\rm MC}$ is therefore mainly due to the deterioration of the B1 sensitivity when the background templates fluctuate.

As shown in the left panel of Fig.~\ref{fig:bb}, the three Asimov curves nearly coincide, while the median values of $R_{\rm MC}$ obtained from the pseudoexperiments exhibit a similar dependence on $m_\chi$ for the three mass ratios. Although accounting for finite background template statistics weakens the Asimov lifetime limits by about $30\%$, the relative sensitivity to boxes of different widths is less affected under the background assumptions considered here. We have also checked that, at each DM mass considered here, the ordering of the median BB lifetime limits for the three mass ratios agrees with that of the baseline B1 Asimov limits.

\section{Results and discussion}
\label{sec:results}

For comparison, we derive limits on the same decay channel using the spectrum of the NFW component extracted from 16 years of INTEGRAL/SPI observations~\cite{Berteaud:2022tws,SPIData}. The NFW template used in the spatial fit traces the line-of-sight integral of the DM density, as expected for the Galactic decay signal in Eq.~\eqref{eq:flux}. The spectrum covers 30~keV to 8~MeV in 22 logarithmic bins and two narrow bins around the 511 and 1809~keV lines~\cite{Berteaud:2022tws}.

For consistency with the spatial template used to extract the SPI spectrum, we adopt the NFW profile with $r_s=9.98$~kpc and $\rho_s=2.2\times10^{-24}~{\rm g\,cm^{-3}}$ used in Ref.~\cite{Berteaud:2022tws}. The $\mathcal{D}_{\rm SPI}$ factor integrated over the SPI region of interest, $|\ell|,|b|\leq47.5^\circ$, is $\mathcal D_{\rm SPI}=1.289\times10^{29}~ {\rm keV\,cm^{-2}}$~\cite{Calore:2022pks}. Following Appendix~C of Ref.~\cite{Berteaud:2022tws}, we fold the predicted photon flux with the SPI energy redistribution matrix $R^{\rm SPI}_{jk}$ provided in Ref.~\cite{SPIData}, which maps the 377 incident-energy bins onto the 24 measured energy channels. At $\tau_\chi=\tau_{\rm ref}$, the expected signal rate per unit area in channel $j$ is
\begin{equation}
 r_j^\chi =
 \frac{\mathcal D_{\rm SPI}}{4\pi m_\chi\tau_{\rm ref}}
 \sum_k R^{\rm SPI}_{jk}
 \int_{E_k^{\rm lo}}^{E_k^{\rm hi}} dE\,\frac{dN_\gamma}{dE},
 \label{eq:spi_signal}
\end{equation}
where $E_k^{\rm lo}$ and $E_k^{\rm hi}$ are the boundaries of the $k$th incident-energy bin. For the box spectrum, only the part of each bin that overlaps $[E_-,E_+]$ contributes to the integral.

Denoting the fitted rate per unit area of the NFW component in channel $j$ and its statistical uncertainty by $r_j$ and $\sigma_j$, respectively, we fit the signal amplitude $A=\tau_{\rm ref}/\tau_\chi$ using
\begin{equation}
 \chi^2_{\rm SPI}(A)=\sum_{j=1}^{24}
 \frac{(r_j-A r_j^\chi)^2}{\sigma_j^2},\qquad A\geq0.
 \label{eq:spi}
\end{equation}
We retain negative fitted rates and neglect correlations between channels. We obtain the one-sided 95\% C.L. upper limit on $A$ from $\chi^2_{\rm SPI}(A_{95})-\chi^2_{\rm SPI}(\widehat A)=2.71$, where $\widehat A$ minimizes $\chi^2_{\rm SPI}$ for $A\geq0$.

\begin{figure*}[tbp]
 \centering
 \includegraphics[width=.485\textwidth]{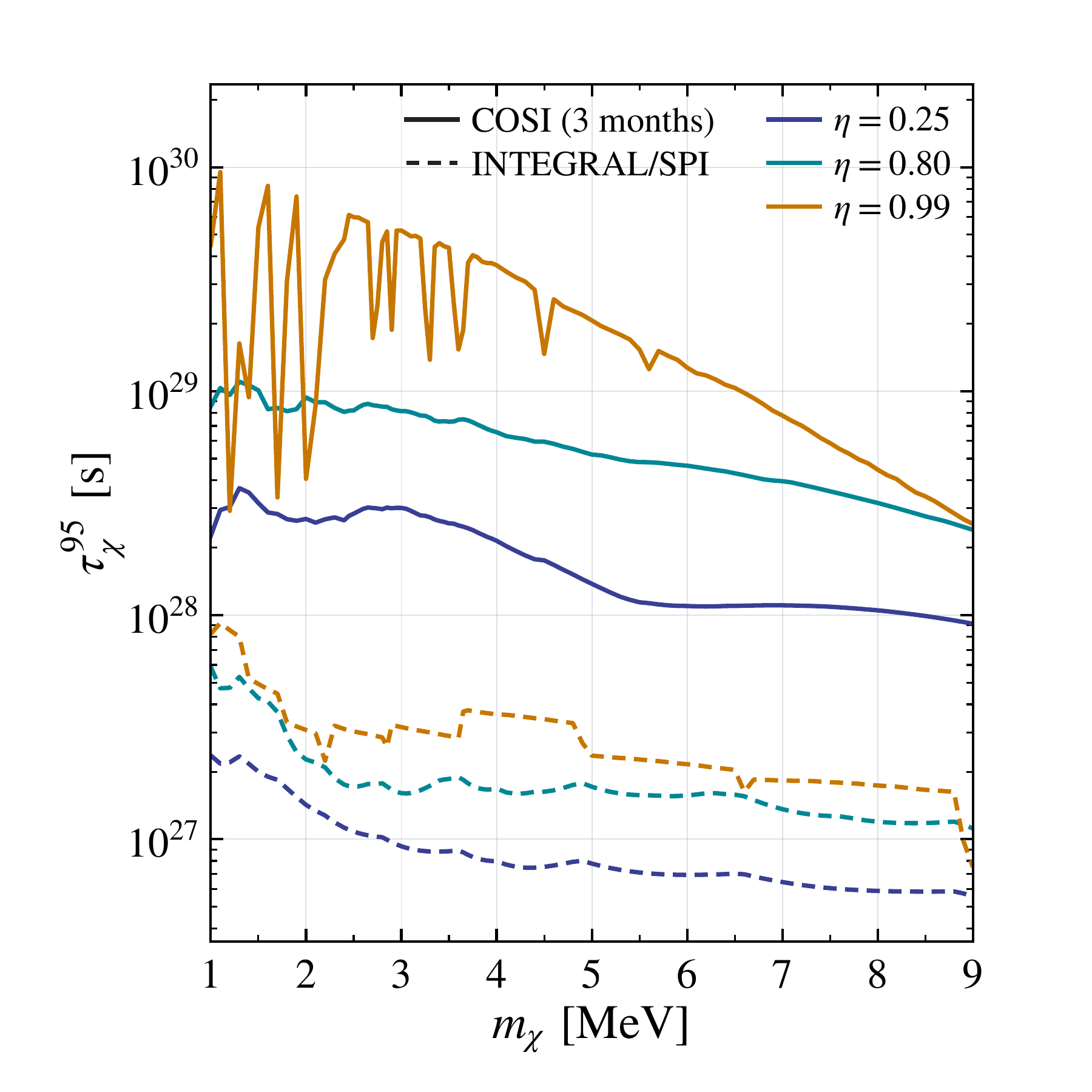}\hfill
 \includegraphics[width=.50\textwidth]{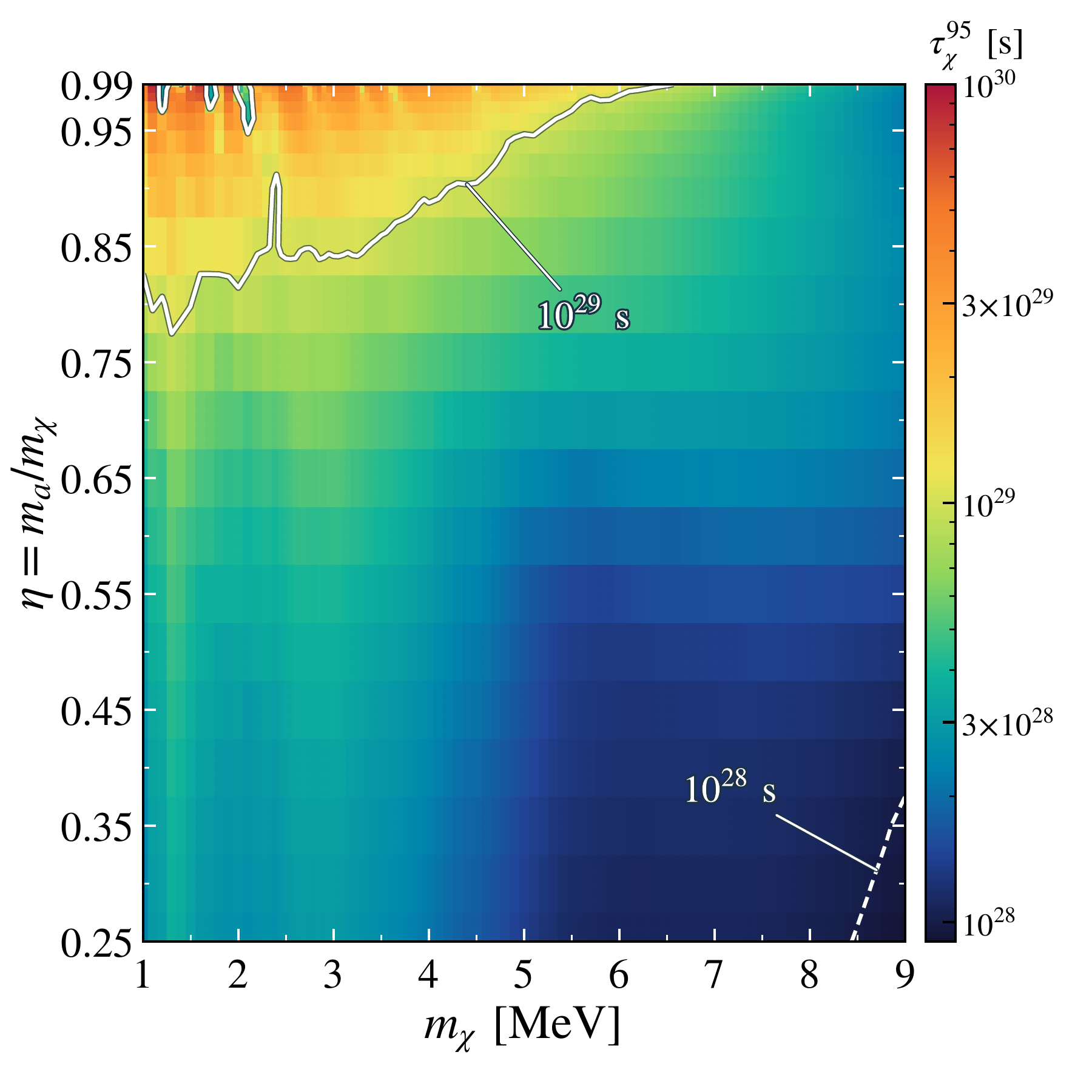}
 \caption{95\% C.L. lower limits on the DM lifetime. The left panel compares the projected COSI limits (solid curves) with the limits we derive from the INTEGRAL/SPI halo spectrum (dashed curves) for three values of $\eta=m_a/m_\chi$. The right panel shows the projected COSI limits in the $(m_\chi,\eta)$ plane. The solid and dashed white contours correspond to $\tau_\chi^{95}=10^{29}$ and $10^{28}$~s, respectively. The COSI projections in both panels use three months of background-only Asimov data with Full and B1.}
 \label{fig:spi}
\end{figure*}

The left panel of Fig.~\ref{fig:spi} compares the limits derived from the measured SPI halo spectrum with our three-month COSI projections. The improvement is most pronounced for narrow boxes. For $\eta=0.99$ and DM masses of a few MeV, the projected COSI limits can exceed the SPI limits by two orders of magnitude. For $\eta=0.80$, the improvement is typically a factor of a few tens. For the broadest box in our scan ($\eta=0.25$), the photons from each decay span nearly the entire energy range below $m_\chi/2$. Even in this case, three months of COSI observations could probe DM lifetimes of order $10^{28}$~s throughout the mass range considered here, improving on the SPI limits by a factor of about 10--30. We note that the two analyses also differ in their adopted DM halo parameters, sky coverage and treatment of the background.

The right panel of Fig.~\ref{fig:spi} shows the projected lifetime limits in the $(m_\chi,\eta)$ plane for our baseline analysis. The dashed and solid curves correspond to $\tau_\chi^{95}=10^{28}$ and $10^{29}$~s, respectively. For a given lifetime, the mass pairs for which the projected lower limit exceeds this lifetime would be excluded at 95\% C.L.

For $\tau_\chi=10^{28}$~s, almost the entire region shown in the figure can be probed with three months of COSI observations. Only for DM masses above about 8~MeV does the lifetime limit fall below $10^{28}$~s for the broadest boxes. For a lifetime of $10^{29}$~s, however, the solid curve moves rapidly towards $\eta=1$ as $m_\chi$ increases. At $m_\chi=4$~MeV, COSI could still probe boxes several hundred keV wide, whereas at $m_\chi=6$~MeV the accessible widths are of order 100~keV or less. Above about 6.5~MeV, none of the boxes in our scan can be probed at this lifetime. At fixed $\eta$ and $\tau_\chi$, the total photon flux decreases as $1/m_\chi$ and the box width increases linearly with $m_\chi$. The differential flux inside the box therefore falls as $1/m_\chi^2$ before convolution with the detector response.

At low DM masses, we also find small regions near $\eta=1$ where the projected limit falls below $10^{29}$~s. At $m_\chi\simeq 2$~MeV, for instance, the line mask removes all bins whose centers lie inside the narrowest box. As $\eta$ decreases, the lower endpoint moves out of these intervals and the sensitivity improves. Further broadening the box weakens the limit again. Thus, at $m_\chi=2$~MeV and $\tau_\chi=10^{29}$~s, only an intermediate range of ALP masses would be excluded, both narrower and broader boxes would remain allowed.

\section{Conclusions}
\label{sec:discussion}

We have studied the sensitivity of COSI to Galactic DM decay through $\chi\to\nu a$, followed by the prompt decay of the ALP into two photons. The resulting photon spectrum has a sharp upper endpoint at $m_\chi/2$, which coincides with the line energy in $\chi\to\nu\gamma$. For a given DM mass and lifetime, the total photon flux from the cascade is independent of the ALP mass. The distribution of these photons in energy, however, depends strongly on the mass hierarchy between $\chi$ and $a$.

Using the three-month DC4 simulation, we find that varying the ALP mass alone can change the projected 95\% C.L. lower limit on the DM lifetime by more than an order of magnitude. The strongest limits are generally obtained for nearly degenerate masses, in which case the ALP is produced almost at rest and both photons have energies close to $m_\chi/2$. An exception occurs when the narrow box falls within an energy interval excluded around a prominent background line. In this case, decreasing the ALP mass broadens the box towards lower energies and can improve the sensitivity by bringing part of the signal back into the fit. 

As the ALP mass decreases at fixed $m_\chi$, the photon spectrum extends towards lower energies, while its upper endpoint remains at $m_\chi/2$. To investigate how much the photons away from the upper endpoint contribute to the sensitivity, we have compared a fit within $\pm100$~keV of $m_\chi/2$ with a fit over the full reconstructed-energy range of $0.2$--$5$~MeV. Extending the fit can strengthen the projected lifetime limit by more than an order of magnitude at large DM masses. At fixed $\eta=m_a/m_\chi$, the box width increases linearly with $m_\chi$. Furthermore, at higher energies, even photons emitted close to the upper endpoint are more likely to deposit only part of their energy in the detector.

We find that the largest gain in sensitivity from extending the fit to the full energy range occurs at large DM masses and intermediate mass ratios around $\eta\simeq0.7$. In this mass regime, the gain initially increases as $\eta$ decreases, since an increasing fraction of the photons is emitted outside the endpoint window. Further decreasing $\eta$, however, gives rise to a broad continuum that can be partially accommodated by varying the background normalizations, reducing the gain from the full-spectrum analysis. At smaller DM masses, the intrinsic box width is smaller for a given $\eta$, and a larger fraction of the signal remains within the endpoint window. The improvement in sensitivity is therefore generally less pronounced.

In our baseline analysis, we allow the normalizations of the individual background components to vary independently while keeping their spectral shapes fixed. We also examine the impact of statistical uncertainties by performing a Barlow--Beeston analysis. For equal simulation and observation exposures, the projected Asimov lifetime limits weaken by about $30\%$. Nevertheless, our background-only pseudoexperiments indicate that the relative sensitivity to boxes of different widths remains largely unchanged.

Even for the broadest box in our scan, three months of COSI observations could probe DM lifetimes of order $10^{28}$~s over the mass range considered here. For the three representative mass ratios, the projected lifetime limits are typically one to two orders of magnitude stronger than those we derive from 16 years of INTEGRAL/SPI observations. The improvement is particularly pronounced for nearly degenerate DM and ALP masses. For a DM lifetime of $10^{29}$~s, the range of accessible box widths decreases rapidly with increasing $m_\chi$. At fixed $\eta$ and $\tau_\chi$, the differential photon flux inside the box falls as $1/m_\chi^2$, owing to both the decrease in the DM number density and the increase in the box width. As a result, while boxes several hundred keV wide can still be probed at $m_\chi=4$~MeV, only nearly degenerate DM and ALP masses are accessible at $m_\chi=6$~MeV. For broad boxes, the photon energy spectrum alone can be difficult to distinguish from the background. A joint analysis of the reconstructed energies and Compton angles could further exploit the angular distribution of Galactic DM decay and improve the sensitivity of COSI to such signals.

\begin{acknowledgments}
This work was supported by the National Natural Science Foundation of China under Grant No. 12305111, by the Jiangxi Provincial Natural Science Foundation 20252BAC200168, by the Jiangxi Provincial Department of Education Scientific Research Program No. GJJ2200375, and by the National Gravitation Laboratory Open Research Projects NGL-2026-027.

\end{acknowledgments}

\appendix
\section{Grouping of background components}
\label{app:groups}

The DC4 mock observation includes 12 background-component files and 71 astrophysical source files~\cite{COSI_DC4}. Since the intensities of the individual backgrounds may differ from those assumed in the simulation, we allow their normalizations to vary in our baseline analysis. However, some of the simulated samples contain relatively few events, while others have similar spectral shapes. Allowing all 83 normalizations to vary independently can thus introduce considerable degeneracies in the spectral fit. We therefore combine these samples into 14 background templates according to their physical origin and source class, as summarized in Table~\ref{tab:groups}.

For the particle backgrounds, we combine primary protons and $\alpha$ particles into one group, and secondary protons, primary and secondary electrons and positrons into another. We treat atmospheric photons and neutrons separately and assign an independent normalization to the activation induced by passages through the South Atlantic Anomaly. For the astrophysical sources, we generally combine samples belonging to the same source class. We retain the Crab Nebula as an individual source, which alone accounts for about one third of the events from the 71 astrophysical source files after the line selection.

For each group, we sum the simulated counts in each reconstructed-energy bin to obtain $B_{ki}$ in Eq.~\eqref{eq:cosi_background_counts}. The individual samples within a group thus share the same normalization $\alpha_k$, and their relative contributions are fixed by the simulation.

As shown in Table~\ref{tab:groups}, the diffuse cosmic photon background alone accounts for nearly half of the events retained in \textit{Full}. Together with atmospheric photons and primary cosmic-ray nuclei, it accounts for $80.3\%$ of the total background. The seven groups formed from the 12 background-component files contribute $92.9\%$ of the total events, with the remaining $7.1\%$ coming from the 71 astrophysical source files.

\begin{table*}[tbp]
 \centering
 \small
 \setlength{\tabcolsep}{3pt}
 \renewcommand{\arraystretch}{1.12}
 \begin{tabular*}{\textwidth}{@{\extracolsep{\fill}}p{.235\textwidth}p{.405\textwidth}rrr@{}}
 \toprule
 Template & Simulated contributions & Files & Events & Share (\%)\\
 \midrule
 \raggedright Cosmic diffuse photons & \raggedright Diffuse extragalactic emission & 1 & $42\,488\,045$ & 49.98\\
 \raggedright Galactic diffuse emission & \raggedright \texttt{GalTotal\_SA100\_F98} & 1 & $3\,656\,961$ & 4.30\\
 \raggedright Albedo photons & \raggedright Atmospheric photons & 1 & $15\,629\,312$ & 18.39\\
 \raggedright Albedo neutrons & \raggedright Atmospheric neutrons & 1 & $804\,364$ & 0.95\\
 \raggedright Primary nuclei & \raggedright Primary protons and $\alpha$ particles & 2 & $10\,154\,010$ & 11.95\\
 \raggedright Other charged particles & \raggedright Secondary protons, primary and secondary electrons and positrons & 5 & $3\,956\,670$ & 4.65\\
 \raggedright SAA activation & \raggedright Radioactive activation induced during passages through the South Atlantic Anomaly (SAA) & 1 & $2\,308\,739$ & 2.72\\
 \midrule
 \raggedright Nucleosynthesis & \raggedright Nuclear lines (including $^{26}\mathrm{Al}$ and $^{60}\mathrm{Fe}$) and positron line and continuum emission from $^{26}\mathrm{Al}$ and $^{44}\mathrm{Ti}$ decays & 16 & $255\,828$ & 0.30\\
 \raggedright Galactic compact sources & \raggedright Ten Galactic compact-source samples and one magnetar short burst & 11 & $2\,949\,519$ & 3.47\\
 \raggedright Extragalactic sources & \raggedright Cen~A, NGC~1068, NGC~4151, and the low and high states of 3C~454.3 & 5 & $289\,901$ & 0.34\\
 \raggedright Transient sources & \raggedright Eleven gamma-ray burst samples and six magnetar giant flare samples & 17 & $58\,605$ & 0.07\\
 \raggedright Positron annihilation and novae & \raggedright Galactic bulge, disk and central source, in-flight annihilation, Vela, LMC, M31, Virgo, and the CO nova samples (511~keV, continuum and 478~keV) & 13 & $382\,429$ & 0.45\\
 \raggedright Crab Nebula & \raggedright \texttt{Crab\_DC4} & 1 & $1\,855\,553$ & 2.18\\
 \raggedright Other sources & \raggedright One magnetar, four globular clusters, 4C~71.07, and the flaring and quiescent states of 4C~21.35 & 8 & $212\,988$ & 0.25\\
 \midrule
 Total & & 83 & $85\,002\,924$ & 100.00\\
 \bottomrule
 \end{tabular*}
  \caption{Background templates for the three-month DC4 mock observation. Counts and fractions refer to the 803 unmasked bins in \textit{Full} at $\alpha_k=1$. The upper and lower blocks correspond to the background and astrophysical source files, respectively.}
\label{tab:groups}
\end{table*}

\section{Dependence on the background line selection}
\label{app:numerics}

As discussed in Sec.~\ref{sec:selection}, we exclude the energy bins around prominent background lines to reduce the uncertainties associated with the modeling of their intensities. However, this procedure also removes part of the DM signal, particularly when a narrow box overlaps a background line. It is therefore important to examine how the projected lifetime limits depend on the criteria used to identify and exclude these lines.

In our baseline analysis, we identify background lines with $(n-b)/\sqrt{\max(b,1)}>8$ and exclude the bins within $12$~keV of each selected peak. We consider four alternative selections by varying either the threshold from 8 to 6 or 10, or the exclusion half-width from 12 to 8 or 16~keV, while keeping the other parameter fixed. For each selection, we repeat the analysis at $m_\chi=1$, 2.4, 4, 6, and 9~MeV for $\eta=0.25$, 0.80, and 0.99. For each alternative selection, we calculate the absolute fractional change in the projected lifetime limit relative to that obtained with the nominal mask, $|\tau_{\chi,\rm alt}^{95}/\tau_{\chi,\rm nom}^{95}-1|$, for both Full and Edge with B1.

\begin{table}[tbp]
 \centering
 \setlength{\tabcolsep}{4pt}
 \begin{tabular}{@{}cccccc@{}}
 \toprule
 & & \multicolumn{2}{c}{Full}
   & \multicolumn{2}{c}{Edge}\\
 \cmidrule(lr){3-4}\cmidrule(lr){5-6}
 Threshold & Half-width & Median & Max. & Median & Max.\\
           & (keV) & & & &\\
 \midrule
 6  & 12 & 1.9\% & 9.4\%  & 0\% & 75.3\%\\
 10 & 12 & 2.0\% & 24.8\% & 0\% & 40.1\%\\
 \midrule
 8  & 8  & 6.3\% & 18.7\% & 0\% & 49.1\%\\
 8  & 16 & 5.2\% & 52.3\% & 0\% & 93.0\%\\
 \bottomrule
 \end{tabular}
 \caption{Median and maximum absolute percentage changes in the projected 95\% C.L. lower limits on $\tau_\chi$ relative to the nominal line mask (threshold of 8 and half-width of 12~keV). For each alternative mask, we use the background-only Asimov data with B1 and consider the 15 combinations of $m_\chi$ and $\eta$ described in the text.}
 \label{tab:masks}
\end{table}

As shown in Table~\ref{tab:masks}, the Full limits are generally less sensitive to the choice of the peak threshold than to the width of the excluded intervals. The median changes are about $2\%$ when varying the threshold and $5$--$6\%$ when varying the half-width. Larger changes occur at low DM masses, where several prominent background lines lie within the energy range of the photon signal. Nevertheless, for all five masks, the projected Full limits improve with increasing $\eta$ at each of the five DM masses considered here.

For Edge, the median change in the Edge limits vanishes for all four alternative masks. This is because, for more than half of the mass combinations considered here, the bins affected by the change in the line mask lie entirely outside the endpoint window. 

\section{Asimov lifetime limits with finite background statistics}
\label{app:bb_quadratic}

We derive an approximate relation between the BB and B1 Asimov lifetime limits for the equal exposures assumed in Sec.~\ref{sec:bb}. For the background-only Asimov data, $M_{ki}=B_{ki}$ and $n_i=b_i\equiv\sum_k B_{ki}>0$. For a Poisson count $b$ and a predicted mean $b+\delta$, the contribution to the likelihood ratio statistic for $|\delta|\ll b$ is
\begin{equation}
 2\left[\delta-b\ln\left(1+\frac{\delta}{b}\right)\right]
 \simeq \frac{\delta^2}{b}.
 \label{eq:app_bb_expansion}
\end{equation}

Writing $\alpha_k=1+\epsilon_k$, we obtain for B1
\begin{equation}
 q_{\rm B1}(A)\simeq\min_{\boldsymbol\epsilon}
 \sum_i\frac{r_i^2}{b_i},\qquad
 r_i=As_i+\sum_k B_{ki}\epsilon_k.
 \label{eq:app_bb_b1}
\end{equation}
Here $r_i$ is the residual number of events in bin $i$ after allowing for shifts in the background normalizations.

In BB, we can also vary the expected counts $\theta_{ki}$ in each bin. We denote the reduction in the total expected background counts in bin $i$ at unit normalizations by $x_i=b_i-\sum_k\theta_{ki}$. To first order in the departures from the background-only fit, the residual in the observation is then $r_i-x_i$. The products $\epsilon_k(\theta_{ki}-B_{ki})$ enter the residual only at second order.

The simulation likelihood in Eq.~\eqref{eq:bb} factors into a Poisson term for the total count in bin $i$ and a multinomial term for its distribution among the components. At fixed $x_i$, the latter is maximized at $\theta_{ki}=B_{ki}(1-x_i/b_i)$. The remaining Poisson term has count $b_i$ and mean $b_i-x_i$. Equation~\eqref{eq:app_bb_expansion} therefore gives a contribution $x_i^2/b_i$ even if some $B_{ki}$ vanish. Combining the observation and simulation terms, we obtain
\begin{align}
 q_{\rm BB}(A)
 &\simeq\min_{\boldsymbol\epsilon,\{x_i\}}
 \sum_i\frac{(r_i-x_i)^2+x_i^2}{b_i}\nonumber\\
 &=\frac{1}{2}\min_{\boldsymbol\epsilon}\sum_i\frac{r_i^2}{b_i}
 \simeq\frac{1}{2}q_{\rm B1}(A),
 \label{eq:app_bb_ratio_q}
\end{align}
where the first term in the numerator measures the discrepancy between the predicted and observed counts, while the second term penalizes deviations from the simulated background counts. The minimum in each bin occurs at $x_i=r_i/2$. Thus, for equal exposures, the variation of the background templates compensates for half of the residual in each bin. Since the factor of $1/2$ is independent of the background normalizations, it can be taken outside the minimization over $\boldsymbol{\epsilon}$.

Since $q(A)\propto A^2$ in this approximation, BB requires a signal amplitude larger by a factor of $\sqrt{2}$ to reach $q(A_{95})=2.71$. Using $\tau_\chi^{95}=\tau_{\rm ref}/A_{95}$, we obtain
\begin{equation}
 \frac{\tau_{\chi,\rm BB}^{95}}{\tau_{\chi,\rm B1}^{95}}
 \simeq \frac{1}{\sqrt{2}}.
 \label{eq:app_bb_ratio_tau}
\end{equation}
This estimate assumes that the quadratic approximation remains valid up to $A_{95}$ and that the nonnegativity constraints on $\alpha_k$ are inactive. It need not hold for individual pseudoexperiments.

\bibliographystyle{apsrev4-2}
\bibliography{main}
\end{document}